\documentclass[10pt,a4paper]{article}
\usepackage[utf8]{inputenc}
\usepackage[T1]{fontenc}
\IfFileExists{lmodern.sty}{\usepackage{lmodern}}{}
\usepackage[margin=2.4cm]{geometry}
\usepackage{amsmath,amssymb}
\usepackage{graphicx}
\usepackage{xcolor}
\usepackage{authblk}
\usepackage{xspace}

\newcommand{\MADGRAPH}{\textsc{MadGraph}\xspace}
\newcommand{\MGvATNLO}{\MADGRAPH{}5\_a\MCATNLO}
\newcommand{\MCATNLO}{\textsc{mc@nlo}\xspace}\newcommand{\SHERPA} {{\textsc{sherpa}}\xspace}

\usepackage[expansion=false]{microtype}
\usepackage{verbatim}
\usepackage{comment}

\usepackage[export]{adjustbox}

\usepackage[numbers,sort&compress]{natbib}

\usepackage[colorlinks=true,linkcolor=blue!60!black,urlcolor=blue!60!black,citecolor=blue!60!black]{hyperref}

\newcommand{\pT}{p_{\mathrm{T}}}
\newcommand{\costh}{\cos\theta^{*}}
\newcommand{\fL}{f_{\mathrm{L}}}

\title{\hfill ~\\[-30mm]
\phantom{h}\hfill\mbox{\small COMETA-2026-51}\\
\phantom{h}\hfill\mbox{\small LAPTH-062/26}\\[0.5cm]
\vspace{13mm}\textbf{
Machine learning for polarisation tagging of hadronic boosted bosons: a community roadmap}}

\author[1]{Tom Allene}
\author[2]{Erik Bachmann}
\author[3]{Marco Baioletti}
\author[4]{Aritra Bal}
\author[5]{Maryam Bayat Makou}
\author[5]{Saptaparna Bhattacharya}
\author[6]{Michael Binder}
\author[2]{Maren Buhring}
\author[7]{Alessandro Calandri}
\author[3,8]{Costanza Carrivale}
\author[9]{Songshaptak De}
\author[1]{Isaac Telford Ehle}
\author[3,8]{Luca Della Penna}
\author[10]{Michele Gallinaro}
\author[11]{Antonio Giannini$^{*}$}
\author[2]{Mareen Hoppe}
\author[12,17]{Henning	Kirschenmann}
\author[5]{Markus Klute}
\author[13,14]{Lorenzo Mai}
\author[15]{Benedikt Maier}
\author[2]{Joany Manjarres Ramos}
\author[8]{Valentina Mariani}
\author[16]{Ankita Mehta}
\author[3,8]{Fabrizio Napolitano}
\author[12,17]{Nurfikri Norjoharuddeen}
\author[18]{Giovanni Pelliccioli$^{*}$}
\author[19,20]{Rene Poncelet}
\author[21]{Karolos Potamianos$^{*}$}
\author[22]{Matteo Presilla$^{*}$}
\author[18]{Emanuele Re}
\author[23]{Amartya Rej}
\author[2]{Frank Siegert}
\author[4]{Michael Spannowsky}
\author[14]{Giovanni Stagnitto}
\author[8]{Tommaso Tedeschi}

\affil[1]{Universit\'e de Toulouse \& CNRS/IN2P3, L2IT, Toulouse, France}
\affil[2]{Institut f\"ur Kern- und Teilchenphysik, TU Dresden, Dresden, Germany}
\affil[3]{Universit\`a degli Studi di Perugia, Perugia, Italy}
\affil[4]{Institute for Theoretical Physics \& Institute for Quantum Materials and Technologies, Karlsruhe Institute of Technology, Karlsruhe, Germany}
\affil[5]{Department of Physics, Southern Methodist University,  Dallas, Texas, USA}
\affil[6]{Institute of Experimental Particle Physics (ETP), Karlsruhe Institute of Technology, Germany}
\affil[7]{Universit\`a degli Studi \& INFN di Firenze, Firenze, Italy}
\affil[8]{INFN Sezione di Perugia, Perugia, Italy}
\affil[9]{Jo\v{z}ef Stefan Institute, 1000 Ljubljana, Slovenia}
\affil[10]{LIP, Laborat\'{o}rio de Instrumenta\c{c}\~{a}o e F\'{i}sica Experimental de Part\'{i}culas, Lisbon, Portugal}
\affil[11]{University of Science and Technology of China, USTC, Hefei, China}
\affil[12]{Helsinki Institute of Physics, Helsinki, Finland}
\affil[13]{Departamento de Física Teórica y del Cosmos, Universidad de Granada, Campus de Fuentenueva, Granada, Spain}
\affil[14]{Universit\`a degli Studi \& INFN di Genova, Genova, Italy}
\affil[15]{Imperial College, London}
\affil[16]{Ghent University, Belgium}
\affil[17]{Lappeenranta-Lahti University of Technology LUT, Lahti, Finland}
\affil[18]{Universit\`a degli Studi \& INFN di Milano-Bicocca, Milano, Italy}
\affil[19]{Institute of Nuclear Physics, Krakow, Poland}
\affil[20]{Theoretical Physics Department, CERN, Geneva, Switzerland}
\affil[21]{Department of Physics, University of Warwick, Coventry, UK}
\affil[22]{Department of Physics and Astronomy, Texas Tech University, Lubbock, Texas, USA}
\affil[23]{Technische Universit\"at Dortmund, Germany}

\date{\today}

\begin{document}
\maketitle
{\renewcommand\thefootnote{*}%
 \footnotetext{Editors and corresponding authors:\\
 \href{mailto:antonio.giannini@cern.ch}{antonio.giannini@cern.ch}\\
 \href{mailto:giovanni.pelliccioli@unimib.it}{giovanni.pelliccioli@unimib.it}\\
 \href{mailto:karolos.potamianos@cern.ch}{karolos.potamianos@cern.ch}\\
 \href{mailto:matteo.presilla@cern.ch}{matteo.presilla@cern.ch}}}

\begin{abstract}

Current measurements of electroweak (EW) boson polarisation at the LHC rely on leptonic decays. Statistically limited analyses will benefit substantially from including hadronic decays of boosted $W$ and $Z$ bosons. We review recent advances in theory, experimental measurements and analysis tools for EW boson polarisation tagging. We also present original studies of how modern analysis techniques and improved theoretical modelling could help exploit hadronic EW boson decays. This community effort lays the groundwork for more precise studies of the spin structure of multiboson final states in collisions at TeV energies.

\end{abstract}

\newpage
\noindent\rule{\textwidth}{0.2mm}\\[-1cm]
\tableofcontents
\noindent\rule{\textwidth}{0.2mm}

\section{Introduction}

Longitudinally polarised electroweak (EW) bosons ($W$ and $Z$) are the physical remnants of the electroweak symmetry breaking (EWSB) mechanism. In the Standard Model (SM), the scattering of longitudinal bosons is unitarised by delicate cancellations between gauge and Higgs contributions. Therefore, measuring the production rate for polarised (in particular longitudinal) EW bosons in inclusive diboson production and vector boson scattering (VBS) is a direct probe of the EWSB that is realised in nature, as well as a sensitive portal to new physics. All LHC results to date use fully leptonic decays, which are clean but statistically limited. As an example, the (doubly) longitudinal fraction in VBS is only $\mathcal{O}(5\text{--}10)\%$ of an already rare (unpolarised) process. Hadronic decays of EW bosons offer an order-of-magnitude larger branching fraction and full kinematic reconstruction in the boosted regime, where the decay is contained in a single large-radius jet. Identifying these decays requires new tools, such as polarisation-aware jet taggers, decorrelation techniques, and precise Monte Carlo modelling. These are the main topics scrutinised in this work.
The document is organised as follows. In Section~\ref{sec:semilepintro} we review the state of the art of diboson and VBS measurements and theoretical predictions, with a focus on polarisation-targeted analyses, and give an outlook on the improvements needed to exploit hadronic decays of EW bosons in semi-leptonic final states. In Section~\ref{sec:classML} we present the currently available (or under development) ML-based methods to perform polarisation tagging, classification and regression from LHC multiboson events. In Section~\ref{sec:quantum}, we highlight quantum-computing-inspired strategies, also for polarisation tagging. 
Section~\ref{sec:prospects} is dedicated to the foreseen sensitivity to doubly longitudinal boson-pair signals at the LHC, with specific
simulation-based studies of inclusive production and VBS processes.
In Section~\ref{sec:proposal}, we finally draw our conclusions and outline a concrete roadmap which aims to improve, validate, and compare various polarisation-extraction strategies and theory-modelling tools
in the context of semi-leptonic diboson events.

\section{Towards polarisation measurements in semi-leptonic channels}\label{sec:semilepintro}
In this section, after highlighting the most recent multiboson and polarisation measurements performed by ATLAS and CMS with LHC data, we review the state-of-the-art predictions for polarised-boson templates in (and beyond) the SM, and explore the jet-substructure observables that can be exploited for polarisation tagging of EW bosons. 

\subsection{Experimental status}
At the LHC, EW multiboson processes are now measured with high precision and up to very high energies, where effects of new physics would be largest.

Inclusive diboson production ($WW$, $WZ$, $ZZ$, $W\gamma$, $Z\gamma$) has been widely investigated and measured differentially with Run-2 and Run-3 data~\cite{ATLAS:2025dhf,CMS:2024hey,ATLAS:2025edf,CMS:2021icx,ATLAS:2023dew,CMS:2020gtj,CMS:2024ilq,ATLAS:2026xuq,CMS:2021cxr,ATLAS:2019gey,CMS:2026yaq}, with a precision often exceeding the original projections, owing to detector performance, advanced analysis
techniques, and higher-order SM predictions becoming available (up to NNLO QCD + NLO EW, also matched to parton shower).

Polarisation-sensitive observables have been probed, and stringent 
constraints have been put on anomalous triple-gauge couplings (aTGC) and four-fermion operators through inclusive diboson production.
Notable examples are the recent ATLAS measurement of $W\gamma$ that targeted the so-called
radiation-amplitude-zero (RAZ) effect \cite{ATLAS:2026xuq} and the CMS aTGC analysis in semi-leptonic $WV$ (V = W, Z, hadronically decaying boson) inclusive production \cite{CMS:2026lik}.
In the latter, boosted EW bosons were tagged using the ParticleNet NN architecture~\cite{Qu:2019gqs}.

\begin{figure}[htbp]
\centering
\includegraphics[width=0.4\textwidth]{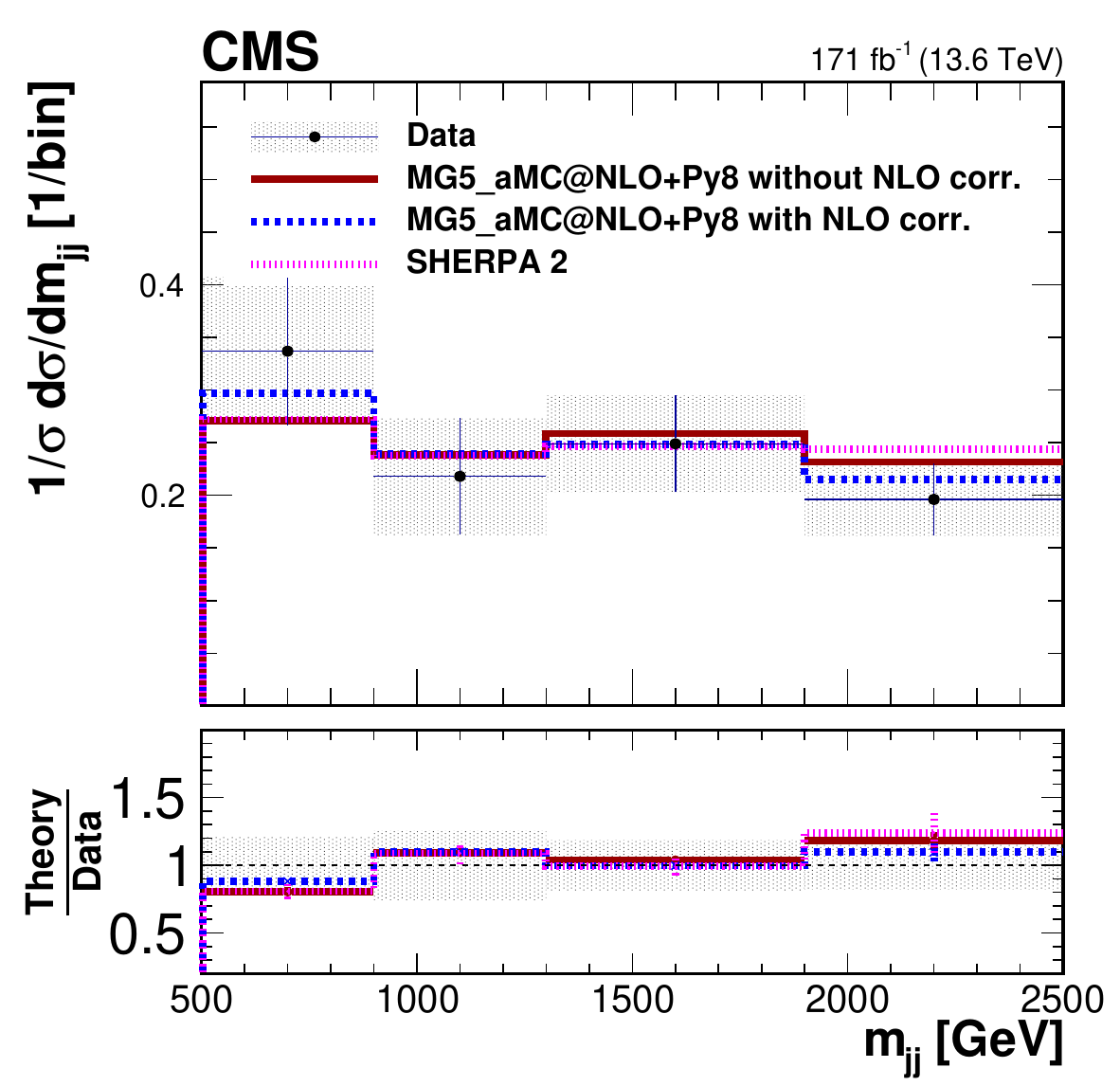}
\includegraphics[width=0.5\linewidth]{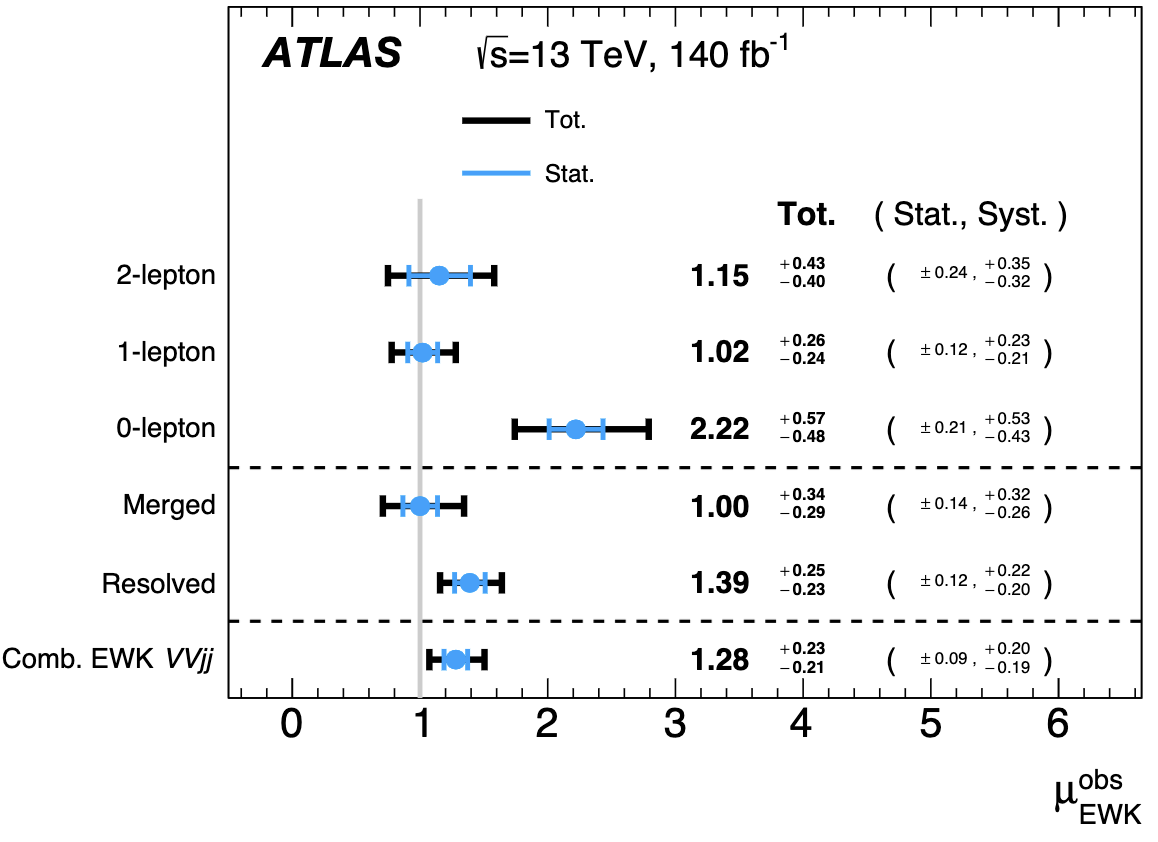}
\caption{Left: CMS measured and predicted normalised $WW$-scattering cross sections, differentially in the invariant mass of the two tagging jets. The measurements are compared with the predictions from the \MGvATNLO (with and without $\mathcal{O}(\alpha_s\alpha^6)$ and $\mathcal{O}(\alpha^7)$ corrections) and \SHERPA generators. 
Figure from Ref.~\cite{CMS:2026gqm}.
Right: ATLAS extracted signal strengths $\mu^{\rm obs}_{\rm EWK}$ for semi-leptonic VBS in the 0-, 1- and 2-lepton channels,
both from the combined fit and from the fits with uncorrelated signal regions. 
Figure from Ref.~\cite{ATLAS:2025omi}.
\label{fig:vvjj}}
\end{figure}

For VBS signatures, all major channels ($W^{\pm}W^{\pm}$, $WZ$, $ZZ$, and $W\gamma$) have already been observed in fully leptonic decay channels~\cite{CMS:2017fhs,ATLAS:2019cbr,ATLAS:2018mxa,CMS:2020gfh,ATLAS:2020nlt,CMS:2022yrl,CMS:2026zxi,CMS:2026gqm}. The most recent CMS measurement in all-leptonic decay channels showcases the importance of including NLO QCD and EW corrections for a proper description of the data, as depicted in the left panel of Fig.~\ref{fig:vvjj}.
The semi-leptonic decay topologies ($WVjj$, $ZVjj$) heavily rely on a signal--background discrimination based on 
DNNs and RNNs, as shown by recent ATLAS \cite{ATLAS:2025omi} and CMS \cite{CMS:2021qzz, CMS:2025dbm} results (see right panel of Fig.~\ref{fig:vvjj}). Such decay channels, which are experimentally challenging because of the large single-boson-plus-jets background and their poor description in the SM (typically only at LO with parton-shower effects via merging or matching), are becoming accessible at the LHC thanks to major advances in ML‑based EW boson tagging. This will make VBS measurements key inputs to upcoming searches for new physics and SMEFT~\cite{Grzadkowski:2010es} interpretations, including the ATLAS and CMS EW global fit. On the modelling side, it is worth noting that the first beyond-LO SM calculations have become available only very recently for the $\ell^{+} \nu_{\ell} + 4j$ final state~\cite{Denner:2026wst}.

Focusing on diboson polarisation measurements, the landscape ranges from LEP to the LHC and encompasses a variety of analysis strategies. At the LHC, not only joint polarisation fractions, \emph{i.e.} the diagonal entries of the spin-density matrix, are being measured, but also off-diagonal elements, which encode valuable information about quantum coherence and entanglement between EW bosons.
Measurements proceed by fitting data with polarised templates, whose construction is itself a challenge being overcome only recently with improved theory predictions. The LO-accurate {\sc MadGraph\_aMC@NLO}
templates can bias fractions by 10--50\%, so NLO-accurate templates are obtained by DNN-based multi-dimensional reweighting to fixed-order NLO~QCD + NLO~EW predictions in the pole approximation. 
Notable examples of such analyses are the single-polarisation measurements in $WZ$ inclusive production \cite{ATLAS:2019bsc,CMS:2021icx}, the
joint-polarisation measurement of the same process~\cite{ATLAS:2022oge} (the first observation of doubly longitudinal states at 7.1$\sigma$), the evidence (4.3$\sigma$) for doubly longitudinal $ZZ$ pairs \cite{ATLAS:2023zrv}, and the high-$\pT(Z)$ analysis \cite{ATLAS:2024qbd} observing the RAZ dip through a dedicated variable and reaching evidence of doubly longitudinal states at high energy.
The first VBS-phase-space polarisation measurements were carried out in same-sign $WW$ \cite{CMS:2020etf,ATLAS:2025wuw} and are statistically limited.
Recent ATLAS and CMS analyses of $H\to ZZ^*\to4\ell$ \cite{CMS:2025anw,ATLAS:2026hye} targeted the spin-density matrix associated with intermediate bosons from the Higgs decay, and rejected the non-entangled pure-longitudinal hypothesis at 4.7 (6) $\sigma$ with the ATLAS (CMS) detectors, representing the first entanglement tests with EW bosons.
Almost all of the measurements reported above were carried out using fully leptonic decay channels.
While the landscape of polarisation measurements is now rather broad, the results should be presented in harmonised language (polarisation fractions, polarised cross sections, spin-density-matrix coefficients). There is currently no agreement on whether $q\bar q$- and $gg$-initiated production of $ZZ,\, WW$ pairs may deserve separate treatment in the polarisation analyses.
More importantly, leptonic channels will remain statistically limited even with the upcoming HL-LHC dataset; therefore, exploiting hadronic decays with boson taggers and matrix-element regressors
is expected to be the way forward.

\subsection{Theory status on polarised templates}\label{sec:theorypol}
A boson's polarisation is not directly observable, but its decay products act as polarimeters.
The modern paradigm of experimental analyses, \emph{i.e.} polarised-template fits, requires polarised differential cross sections for intermediate (on-shell) bosons in the pole (PA) or narrow-width (NWA) approximation, which are generated separately at a given accuracy and then fitted to data, with interference and off-shell effects kept under control.

\begin{figure}
    \centering
    \includegraphics[width=0.4\linewidth,page=2]{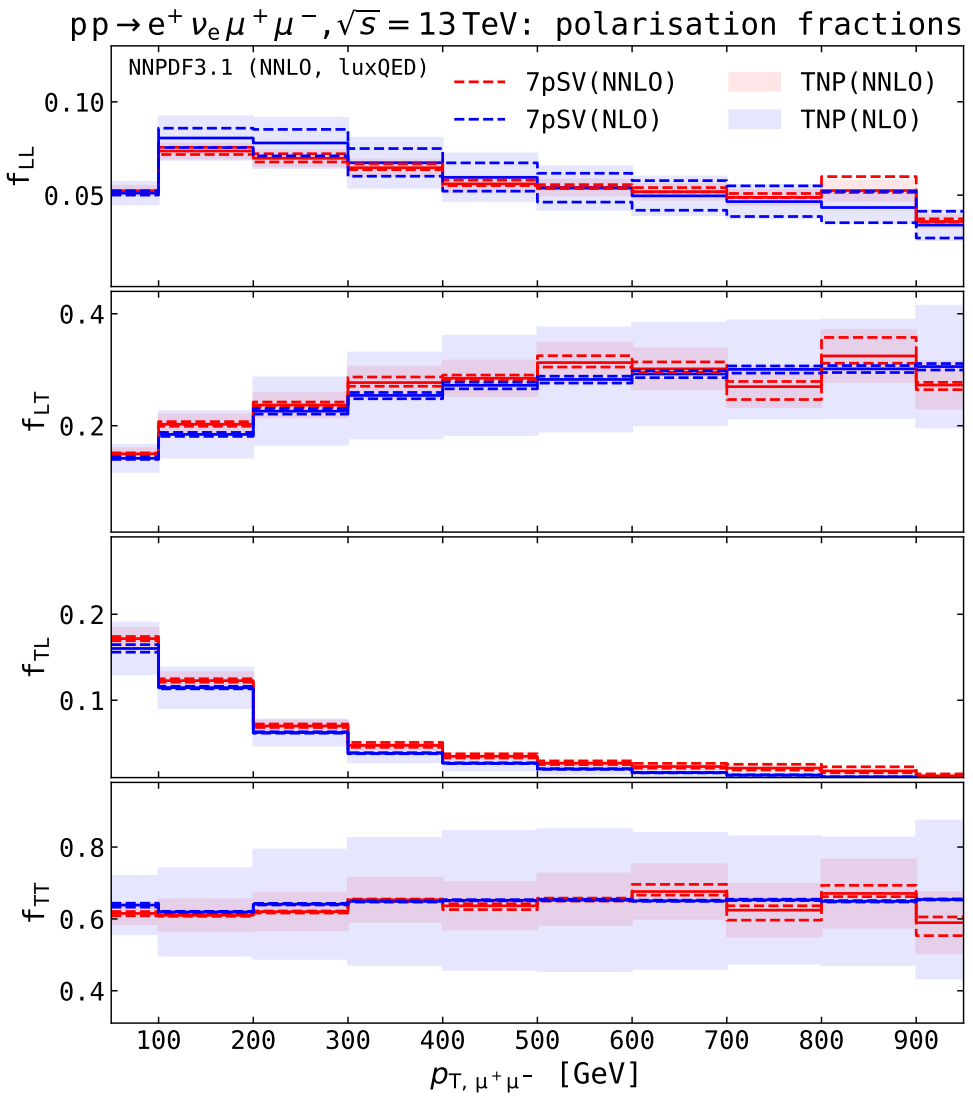}\qquad
    \includegraphics[width=0.4\linewidth,page=2]{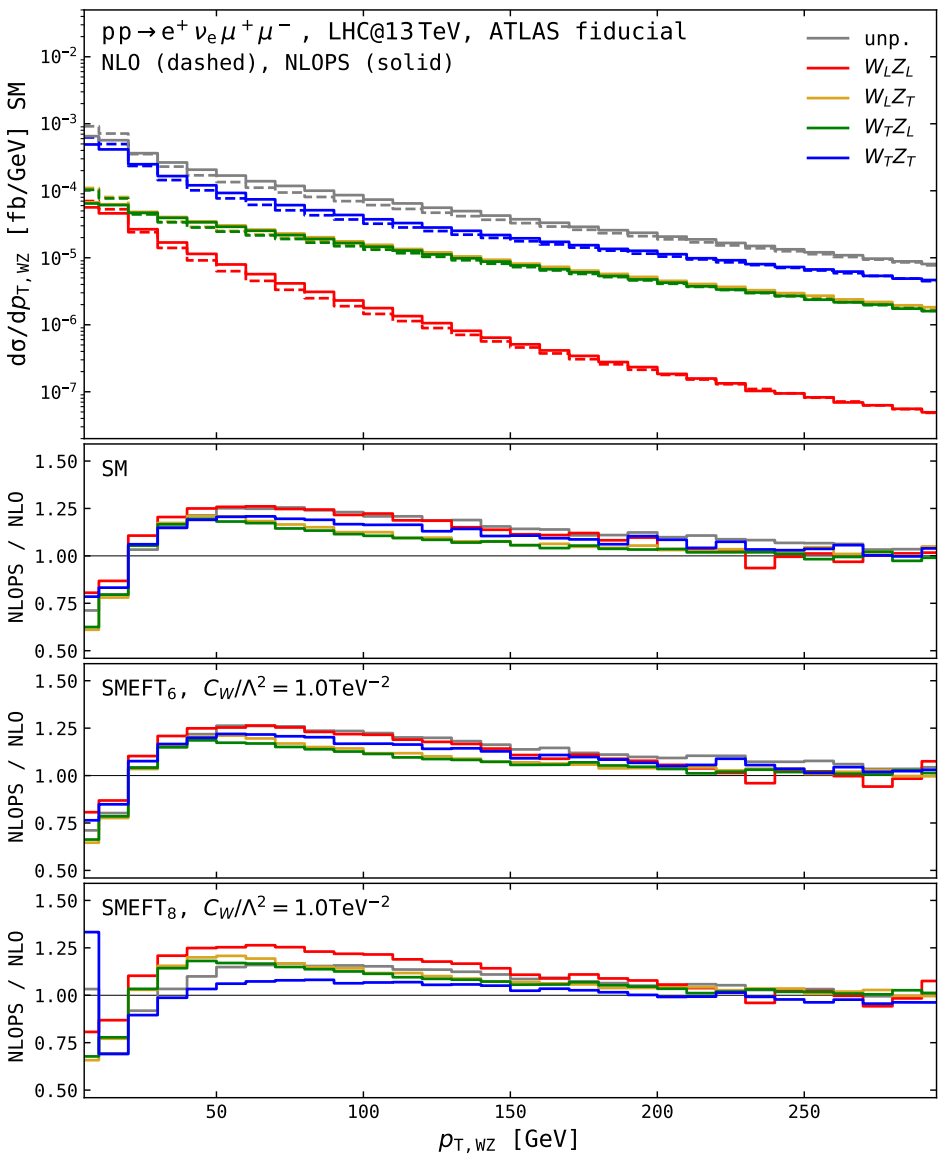}
    \caption{Left: SM joint polarisation fractions differential in the $Z$-boson transverse momentum for inclusive $W^+Z$ LHC production in the fully leptonic decays, with NLO and NNLO QCD-scale uncertainties estimated via conventional scale variations and theory-nuisance parameters. Figure from Ref.~\cite{Pelliccioli:2025com}. Right: SMEFT differential cross sections in the $WZ$-pair transverse momentum in doubly polarised inclusive $W^+Z$ production at NLO QCD + PS, in the presence of linear and quadratic SMEFT terms from the $Q_{W}$ dimension-six operator. Figure from Ref.~\cite{Haisch:2025jqr}.}
    \label{fig:TH-SMEFT}
\end{figure}

Higher-order corrections are essential in this approach, since they have a non-trivial impact on differential polarisation fractions.
In a template fit, insufficiently accurate predictions will therefore lead to biases.
In particular, NNLO~QCD corrections are needed for per cent-level missing higher-order uncertainties. Polarised-template calculations at fixed order reached NNLO~QCD for $W^+W^-$ \cite{Poncelet:2021jmj} and NNLO~QCD + NLO~EW for $WZ$ and $ZZ$ inclusive production with leptonic decays \cite{Carrivale:2025mjy,Pelliccioli:2025com,Denner:2026phn}.
Recently, a study of QCD-scale uncertainties in the theory-nuisance-parameter approach has been performed for joint polarisation fractions in $WZ$ \cite{Pelliccioli:2025com} (see also the left-hand side of Fig.~\ref{fig:TH-SMEFT}).
Recent efforts also include fixed-order predictions for polarised VBS processes at NLO EW \cite{Denner:2025xdz, Denner:2026vmf}.
Several improvements have been achieved for polarised calculations with parton shower matching and merging in publicly available MC event generators such as {\sc MadGraph\_aMC@NLO} \cite{Javurkova:2024bwa}, {\sc SHERPA} \cite{Hoppe:2023uux,Hoppe:2026fge}, and {\sc POWHEG-BOX-RES} \cite{Pelliccioli:2023zpd,Haisch:2025jqr}.
A dedicated COMETA study of polarised $ZZ$ production in the four-lepton decay channel was presented recently \cite{Carrivale:2025mjy}, comparing different treatments of off-shell effects, different matching and merging schemes, and advancing the state-of-the-art SM predictions to the highest currently achievable accuracy, which were confronted with ATLAS simulations \cite{ATLAS:2025jvm}.
For the semi-leptonic channel, an NLO~QCD study was carried out on $ZV$ production at the LHC in both resolved and boosted setups \cite{Denner:2022riz}, finding that the doubly longitudinal signal is rather insensitive to QCD corrections, while transverse and mixed ones are sizably modified by QCD radiative effects.
Polarised predictions for semi-leptonic VBS can only be simulated at LO accuracy with {\sc MadGraph\_aMC@NLO} \cite{BuarqueFranzosi:2019boy}, {\sc SHERPA} \cite{Sherpa:2024mfk}, and {\sc PHANTOM} \cite{Ballestrero:2020qgv}.

The predictions for polarised templates are not limited to the SM but cover new-physics effects as well, with automated anomalous electroweak gauge couplings in the SMEFT being accounted for at exact or approximate NLO QCD accuracy in {\sc POWHEG-BOX-RES} \cite{Haisch:2025jqr, Pelliccioli:2026ltl} and {\sc Sherpa} \cite{Hoppe:2023uux, Hoppe:2026fge, Bachmann:2026yhb}.
Recent studies \cite{Haisch:2025jqr, Pelliccioli:2026ltl, Roberts:2026hxr} show that enhanced new-physics sensitivity can be reached through the polarisation-template fits and via full quantum tomography, \emph{i.e.} both diagonal and off-diagonal entries of the spin-density matrix of boson pairs produced at the LHC (see also the right-hand side of Fig.~\ref{fig:TH-SMEFT}).
Within the COMETA network, a feasibility study investigated the interplay between dimension-six SMEFT effects and EW-boson polarisation in inclusive $WZ$ production \cite{COMETA-POL-WZ-SMEFT-WIP}. 
Dedicated samples for doubly polarised signals (generated with {\sc MadGraph\_aMC@NLO} + {\sc Pythia} + {\sc Delphes}) were compared between SM and SMEFT using a broad set of kinematic observables.
SMEFT operators were ranked by a polarisation-shape metric that quantifies the variation of EFT-to-SM cross-section ratios across the four polarisation configurations, revealing that certain operators affect these configurations differently rather than producing a uniform change in the overall rate.
ML techniques were investigated to discriminate between doubly longitudinal and doubly transverse polarisation configurations, including a binary classifier and a two-output DNN providing separate polarisation information for the $W$ and $Z$ bosons.
Trained on SM polarised samples and subsequently applied to SMEFT samples, the two-output DNN revealed shifts in its output, highlighting the potential of ML techniques to capture modifications in final-state kinematics associated with SMEFT operators and help identify operators that may affect the polarisation structure of the WZ system.
As for SM measurements, polarisation analyses in SMEFT can benefit from the semi-leptonic decay channels to reduce statistical limitations.

The next frontier in the theory community concerns identifying suitable jet-substructure observables for polarisation discrimination and calculating higher-order corrections to hadronic $W/Z$ decays at fixed order and matched to parton showers, both in and beyond the SM.

\subsection{Traditional jet-substructure observables}\label{sec:jetsubstructure}

\begin{figure}
    \centering
    \includegraphics[width=0.45\linewidth]{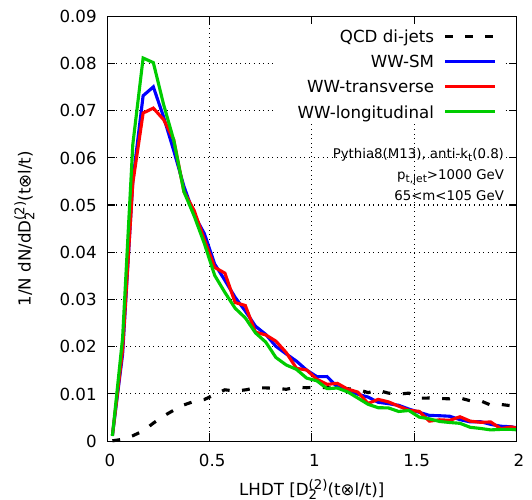}\qquad
     \includegraphics[width=0.36\linewidth, trim={500pt 0pt 500pt 0pt}, clip]{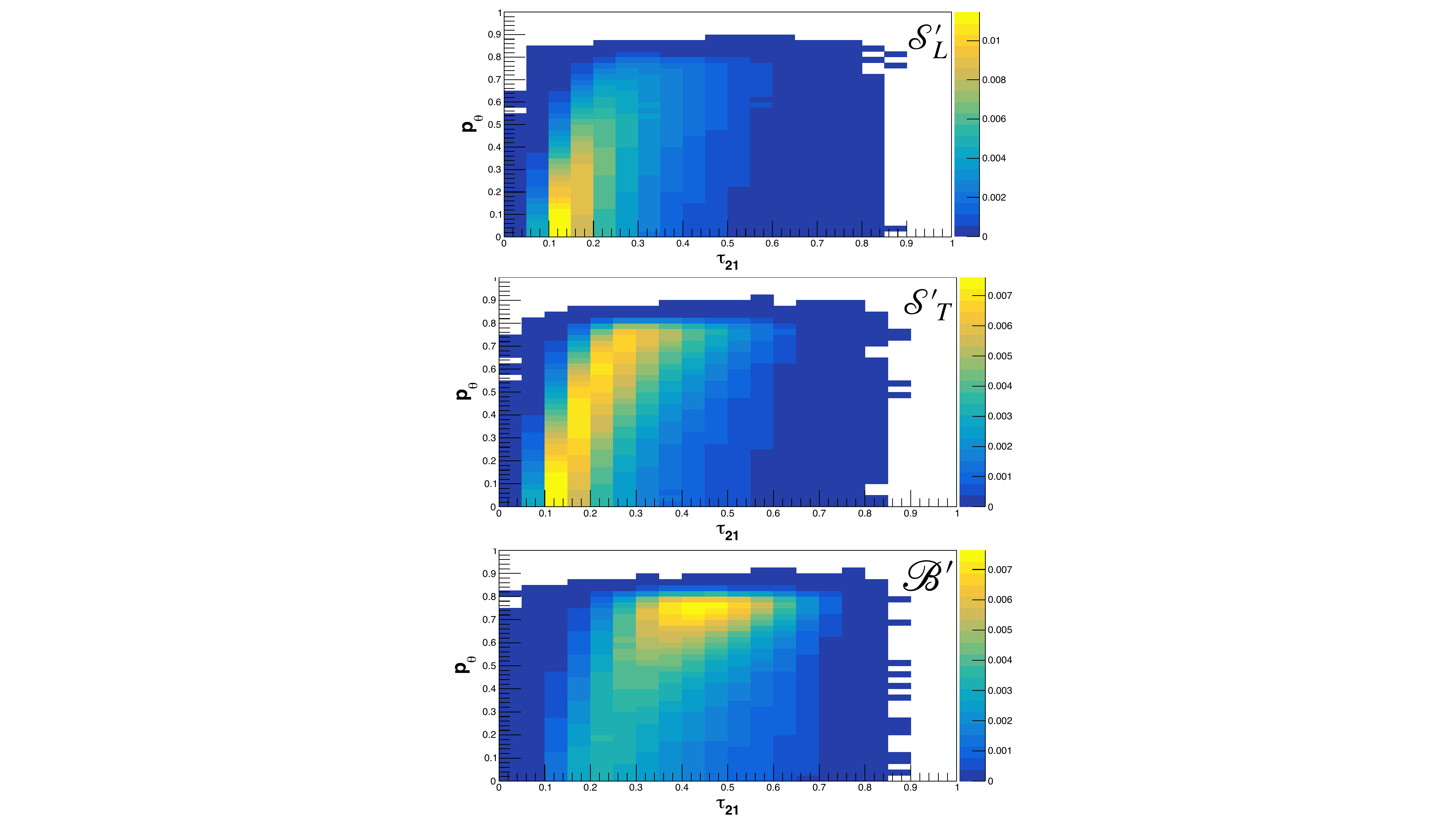}
    \caption{Left: Normalised $D_2$~\cite{Larkoski:2013eya,Larkoski:2014gra} distributions for boosted hadronic $W$ bosons with longitudinal (green) and transverse (red) polarisation and with the SM polarisation mixture (blue), and for QCD dijets (black dashed), for anti-$k_t$ $R=0.8$ jets with $p_T>1$~TeV and $65<m<105$~GeV. $D_2$ separates $W$ from QCD jets, but is almost insensitive to the $W$ polarisation. Taken from Ref.~\cite{Proceedings:2018jsb}. 
    Right: Two-dimensional distributions of the polarisation-sensitive observable $p_\theta$ and the $N$-subjettiness ratio $\tau_{21}$ for (a) longitudinally polarised $W$ jets $\mathcal{S'}_L$, (b) transversely polarised $W$ jets $\mathcal{S'}_T$, and (c) QCD background jets $\mathcal{B'}$. Taken from Ref.~\cite{De:2020iwq}, reproduced with permission of the authors.}
    \label{fig:TH-JSS}
\end{figure}

The identification of jet-substructure observables sensitive to the polarisation of underlying EW bosons produced in LHC processes is a challenge for the community.
While well-established tools discriminate between quark- and gluon-initiated jets, as well as QCD- and EW-boson-initiated jets, polarisation discrimination from hadronic decays with traditional jet-substructure techniques is less developed. 
A broad toolbox of jet-substructure techniques for boosted-boson identification has been developed over the past two decades~\cite{Marzani:2019hun}.
Typical examples include grooming of large-radius jets with e.g.\ \texttt{SoftDrop} \cite{Larkoski:2014wba} and the adoption of prong-sensitive observables such as $N$-subjettiness ratios ($\tau_{21}$) \cite{Thaler:2010tr} and energy-correlation functions ($D_2$) \cite{Larkoski:2013eya, Larkoski:2014gra}.
Such high-level observables represent the baseline against which the ML (and quantum-ML) approaches are compared and benchmarked.
They separate $W/Z$ jets from QCD jets efficiently, but are only indirectly sensitive to the boson polarisation (see Fig.~\ref{fig:TH-JSS}), which is encoded mainly in the energy sharing between the two subjets, i.e.\ in the decay angle in the boson rest frame. 
IRC-safe (or at least Sudakov-safe~\cite{Larkoski:2015lea}) substructure observables remain particularly valuable: they are calculable in perturbative QCD (with resummation where needed), and their non-perturbative corrections are power-suppressed. Combined with grooming, this typically makes them less sensitive to parton-shower and hadronisation modelling than low-level, constituent-based taggers.

In light of a direct exploitation of high-level jet-substructure observables to distinguish between longitudinal and transverse modes of EW bosons, a process-independent technique to extract the longitudinal and transverse polarisation fractions of boosted hadronic $W$ bosons has been proposed \cite{De:2020iwq}. The key observable is $p_\theta =\Delta E^{\mathrm{reco}}/p_W^{\mathrm{reco}}$, defined as the subjets' energy difference normalised to the fat-jet momentum, which, at parton level, equals the decay polar angle in the $W$ rest frame ($|\costh|$). This observable features smaller reconstruction errors compared to traditional opening-angle proxies, especially at large boosts, and represents a good proxy of $|\costh|$ up to $|\costh|\lesssim0.9$.
Hadron-level two-dimensional templates in $p_\theta$ and the $N$-subjettiness ratio $\tau_{21}$ are built for fat jets (soft-drop groomed anti-$k_t$ $R=1.0$ jets) coming from longitudinal
and transverse $W$ bosons (simulated with simplified models for a scalar and pseudoscalar decay $\phi \to WW\to 4q$) as well as from the QCD background, in a boosted kinematic setup ($800<\pT<1000$~GeV). The corresponding distributions, shown in the right plot of Fig.~\ref{fig:TH-JSS}, illustrate the different substructure patterns associated with the two polarisation states and the QCD background. Such templates are then fitted to pseudo-data, using semi-leptonic $WW$ scattering at the HL-LHC as a test process. The proposed method reconstructs the transverse-$W$ fraction at a 20--30\% level with 3-to-10 ab$^{-1}$ luminosity, while the longitudinal-$W$ fraction cannot be distinguished from zero in a SM scenario even with 10~ab$^{-1}$ ($f_L = 0.0075 \pm 0.0045$ for a true 0.0074), because of the tiny doubly longitudinal $WW$ rate and the very large QCD multi-jet background. However, the technique could be sensitive to longitudinal-boson production enhanced by potential BSM effects, and it can be further improved by embedding the $p_\theta$ quantity in a multivariate analysis.

\section{Hadronic-boson polarisation tagging with machine learning}\label{sec:classML}

This section reviews ML approaches to identifying the polarisation of hadronically decaying
EW bosons. After discussing the limitations of current techniques and the opportunities offered by
jet taggers already deployed in ATLAS and CMS, we present three complementary strategies: 
polarisation-blind decorrelated tagging, 
polarisation-aware
classification and regression, 
and amplitude-assisted learning targets.

\subsection{Current techniques for polarisation tagging: limitations and opportunities}

Since all polarisation measurements so far rely on leptons or missing transverse momentum (Section~\ref{sec:semilepintro}), hadronic decays remain unexploited for polarisation, even though their larger branching fractions make them the natural way to access the high-$\pT$ regime. They therefore represent an open challenge for both the experimental and theoretical communities.
Current boson taggers, which identify the particle that initiated a large-$R$ jet from its substructure, efficiently solve the $V$-vs-$q/g$ classification problem and are calibrated using SM standard candles.
These taggers have evolved from combinations of substructure observables to constituent-based graph and transformer networks, such as ParticleNet~\cite{Qu:2019gqs} and Particle Transformer (ParT)~\cite{Qu:2022mxj}, which are already used in ATLAS and CMS (Section~\ref{sec:flavtag}). Their architectures, training infrastructure, and calibration procedures are a natural starting point for polarisation tagging, which can extend rather than replace them.
A natural next step is to separate the polarisation states themselves ($V_L$-vs-$V_T$). This is a substantially harder problem, 
as shown by several phenomenological studies: jet-substructure BDTs leave approximately 33\% contamination at 50\% efficiency~\cite{Dey:2021sug}, and deep learning on energy correlators improves on this only marginally~\cite{Ricci:2022htc}.
While this limits the direct use of existing tools, it motivates new approaches, such as regressing polarisation-sensitive observables instead of classifying individual jets.
Calibration also remains a crucial bottleneck: new methods must come with realistic calibration strategies if they are to be used in ATLAS and CMS analyses in the near future.
Since hadronic analyses have historically lagged behind because of tagger calibration, new measurements can realistically be expected with the full Run-2+3 dataset and at the HL-LHC, making phenomenological groundwork on taggers the necessary first step. Inclusive single-boson production, up to boson $\pT\sim1$~TeV, could serve as measurement and calibration benchmarks, while the flagship targets are the inclusive and VBS semi-leptonic phase spaces.

\subsection{Jet-tagging networks in ATLAS and CMS}
\label{sec:flavtag}

Jet-flavour tagging is one of the most mature applications of ML in collider physics. In ATLAS and CMS, heavy-flavour tagging has evolved rapidly. Early approaches combined impact-parameter, secondary-vertex and soft-lepton information using multivariate methods (\emph{i.e.} MV2c10~\cite{ATLAS:2019bwq} in ATLAS and DeepCSV in CMS~\cite{CMS:2017wtu}). These were followed by deep-learning models using low-level inputs. CMS’s DeepJet~\cite{Bols:2020bkb}, for example, processes jet constituents with convolutional and recurrent layers. ParticleNet~\cite{Qu:2019gqs} represents a jet as an unordered point cloud. Each particle is a node connected to its $k$ nearest neighbours; three EdgeConv blocks update the node features and rebuild the graph in feature space after each layer. The model has about 370k parameters. The ParT~\cite{Qu:2022mxj} replaces this local graph with attention between all pairs of particles. It uses 17 features per particle (kinematics, particle identification and track displacement) and four features per particle pair (angular distance, transverse momentum, momentum fraction and invariant mass), which contribute to the attention scores. ParT has about 2.1M parameters and was trained on the 100M-jet JetClass dataset introduced in the same work. ATLAS’s GN2~\cite{ATLAS:2025dkv} is also a transformer. It processes tracks and jet kinematics, has about 1.5M parameters, and was trained on roughly 190M jets~\cite{Mondal:2024nsa}. It also uses two auxiliary tasks: track-origin classification and vertex grouping. 

\begin{figure}
    \centering
    \includegraphics[width=0.49\linewidth, valign=c]{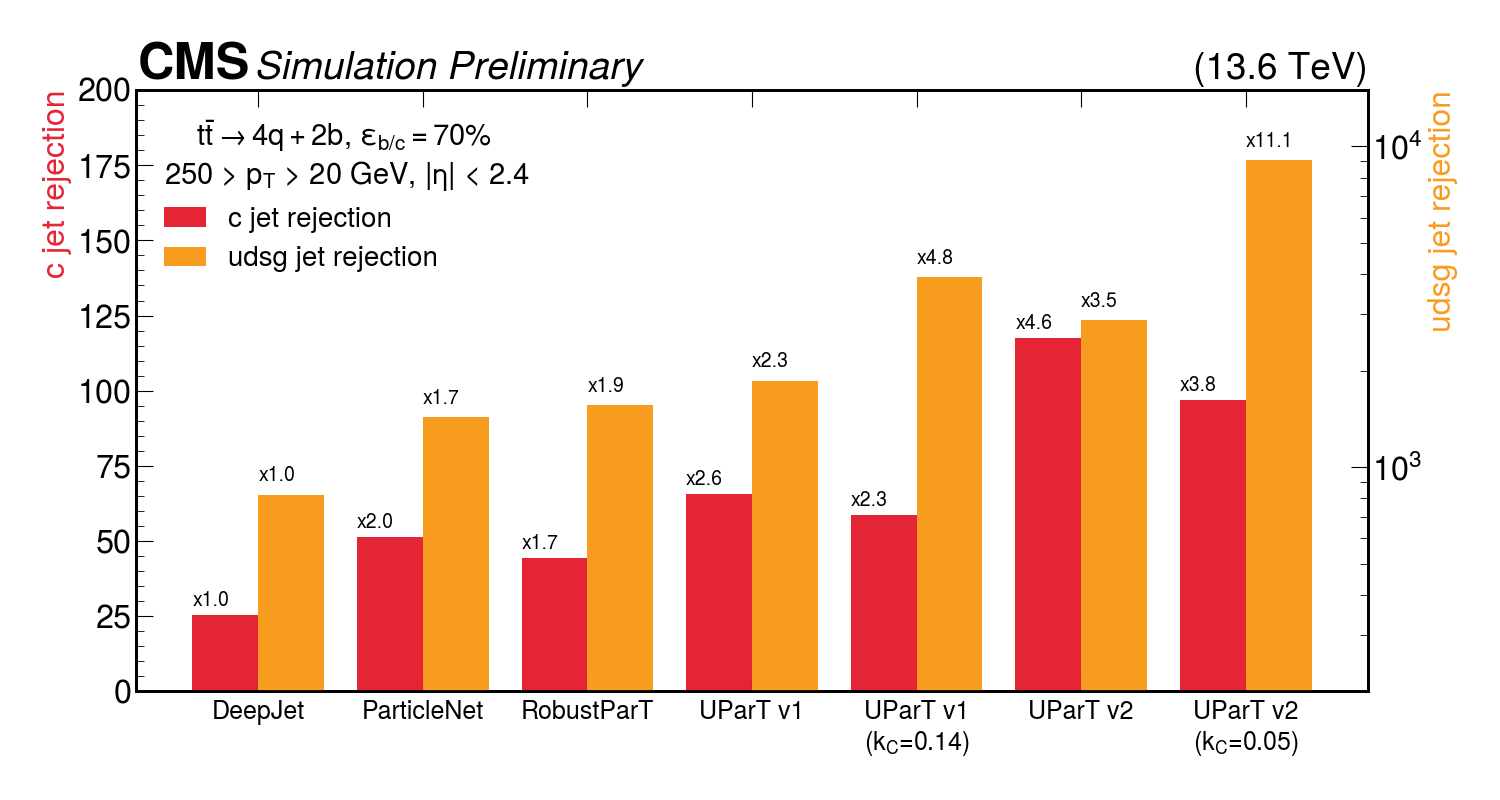}
    \includegraphics[width=0.49\linewidth, valign=c]{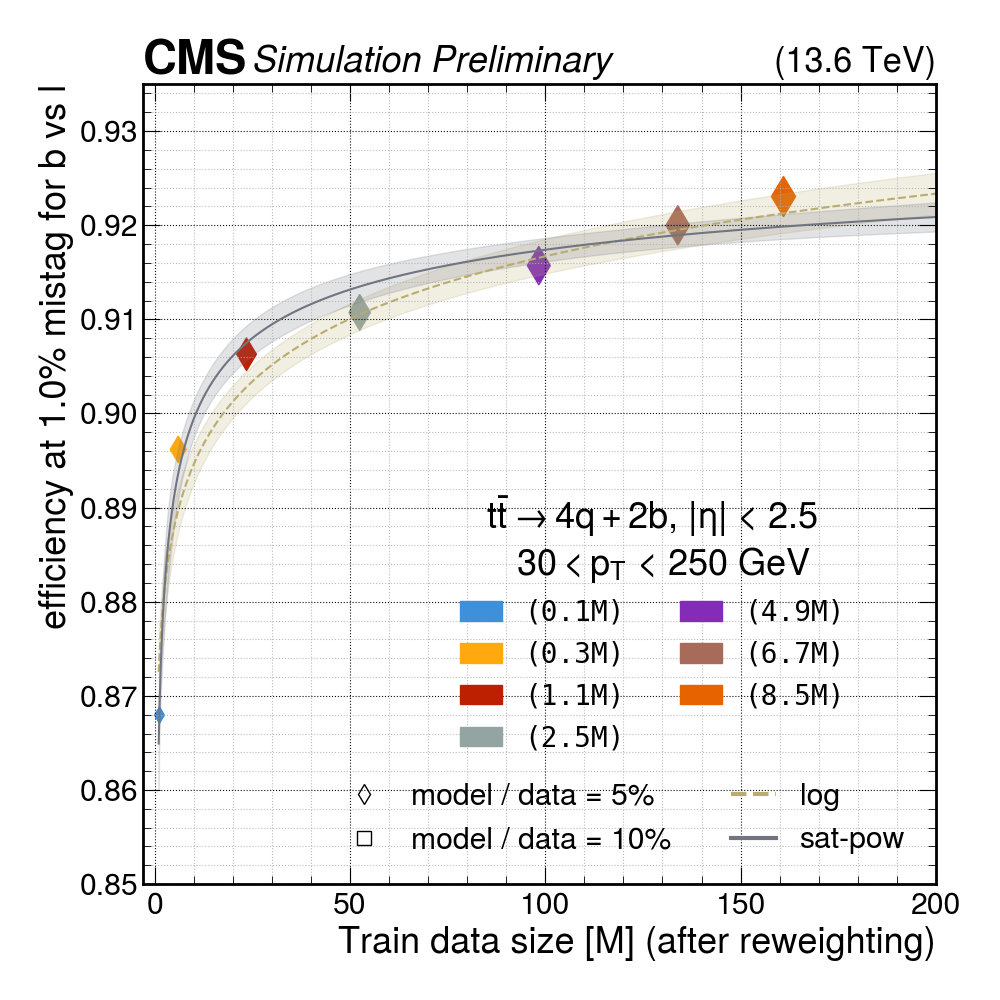}
    \caption{Left: light-flavour ($udsg$, yellow) and $c$-jet (red) rejection at 70\% $b$-jet efficiency for CMS taggers from DeepJet to UParT~v2, evaluated on fully hadronic $t\bar{t}$ events with jet $20 < p_{\mathrm{T}} < 250$~GeV. Right: $b$-jet efficiency at a 1\% light-flavour mistag rate as a function of model and training-set size; the labels give the number of model parameters. The curves are fits with a logarithmic and a saturating power-law function, and the bands show the fit-parameter uncertainty propagated to the curve. Figures adapted from Ref.~\cite{CMS-DP-2025-081}.}
    \label{fig:btag1}
\end{figure}

In Run 3, CMS uses a lightweight ParticleNet at the trigger, and UParT~v2 offline~\cite{CMS-DP-2025-081}: a ParT-based model that simultaneously identifies $b$, $c$, $s$, light-quark, gluon, and hadronic-$\tau$ jets, with flavour-aware energy regression and adversarial training for robustness. 
Figure \ref{fig:btag1} (left) shows the tagger evolution in terms of background (udsg- and c-jet) rejections using LHC Run 2 and Run 3 algorithms developed by CMS, clearly showcasing a significant gain in background rejection as the flavour tagging models improve over time. In ATLAS, GN2 is the default flavour tagger for Run-2 and Run-3 analyses~\cite{ATLAS:2025dkv}. Transformer architectures have also been applied to quark/gluon tagging, including DeParT, a ParT variant that outperforms graph-based and DeepSets taggers~\cite{ATLAS:2023nwp}.

Transformers appear to benefit from large training sets. Transformer taggers trained on fewer jets did not outperform ParticleNet, whereas ParT, trained on 100M jets, did~\cite{ATLAS:2025dkv,Mondal:2024nsa}. In ATLAS, the transition from the graph-network tagger GN1 to GN2 doubled the number of parameters and increased the training set from about 30M to about 190M jets.
Motivated by scaling laws observed for large language models, a natural question is how tagging performance depends on model size and training-set size.
Both experiments find that performance continues to improve roughly logarithmically with these quantities: CMS results are shown in Fig.~\ref{fig:btag1} (right), while ATLAS has studied models trained on up to 7.7 billion jets with 86 million parameters~\cite{ATLAS:2026zdb}. These results suggest that performance has not yet saturated.

The same architectures have been adopted for boosted-object tagging with large-$R$ jets. In ATLAS, the $W/Z$ taggers based on UFO jets~\cite{ATL-PHYS-PUB-2021-029} were followed by constituent-based $W$-boson taggers,
where ParT showed the best performance~\cite{ATLAS:2023zcb}.
GN2X~\cite{ATLAS:2023ber} extends GN2 to large-$R$ jets to identify
$H\to b\bar{b}$ and $H\to c\bar{c}$ decays against top-quark and multijet backgrounds, and sits at the boundary between flavour and boson tagging. 
CMS followed a similar path for large-radius jets, from DeepAK8~\cite{CMS:2020poo} to ParticleNet-based taggers and, more recently, the multi-class Global Particle Transformer (GloParT)~\cite{CMS:2026uph}, the large-$R$ counterpart of UParT.
Transformer-based boson and top taggers are therefore already part of the experimental toolkit, and are the starting point for the polarisation-aware extensions discussed in the following sections.

Beyond its established role described above, flavour tagging may also serve as a tool to directly discriminate between the polarisation states of hadronically decaying electroweak bosons.
A notable example is the proposed use of $c$-tagging in semi-leptonic $H\to WW^{*}$ decays~\cite{Fabbri:2023ncz}.
Identifying the charm jet from the $W\to c\bar{s}$ decay distinguishes the up-type quark from the down-type quark.
This recovers the spin-analysing power needed for polarisation and spin-correlation observables in entanglement studies.

\subsection{3D Designed Decorrelated Tagger}

Current boosted-jet taggers targeting polarisation discrimination (as described in Section~\ref{sec:ATLAStagger}) typically construct a discriminant trained to separate longitudinal ($L$) from transverse ($T$) polarisation modes. 
Because such a classifier directly learns the angular correlations of interest, applying it risks sculpting the decay-angle distribution and biasing a subsequent shape measurement.
An alternative option is to use a QCD-multijet vs. EW-boson tagger that is explicitly \emph{decorrelated} from the polarisation-sensitive observable $X$ (a |$\costh$| proxy built from declustered subjet momenta in the large-$R$ jet rest frame, like the $p_\theta$ variable proposed in Section~\ref{sec:jetsubstructure}), thereby preserving the angular information for unbiased extraction. 
To achieve this, we introduce a three-dimensional extension of the Designed Decorrelated Tagger (DDT) \cite{Dolen:2016kst}  that simultaneously decorrelates an existing tagger score from the soft-drop mass and the observable $X$ (parameterised via $(\rho=2\mathrm{log}(m/p_{\mathrm{T}}), p_{\mathrm{T}}, X)$).
At a fixed working point, this guarantees a flat QCD selection efficiency across mass, $p_{\mathrm{T}}$ and $X$, thereby enabling mass-based data-driven background estimation without sculpting the distribution across all bins of $X$. 

\begin{figure}
    \centering
    \includegraphics[width=0.49\linewidth]{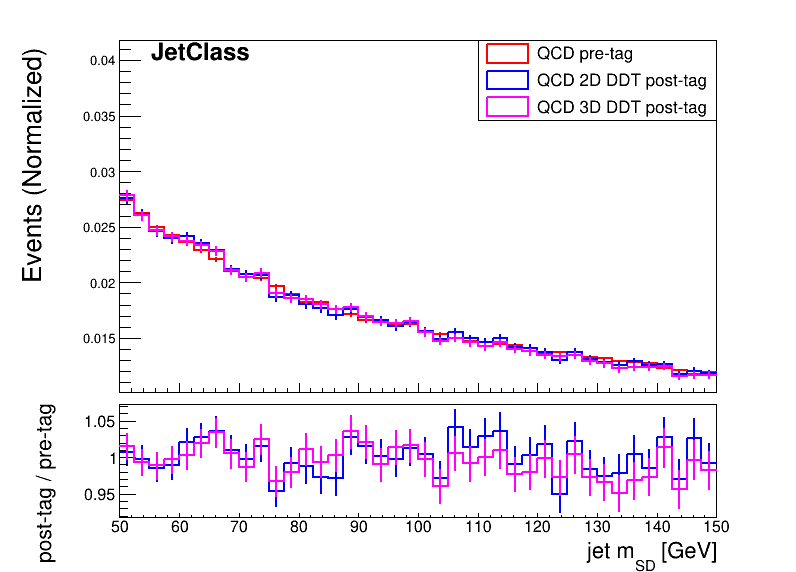}
    \includegraphics[width=0.49\linewidth]{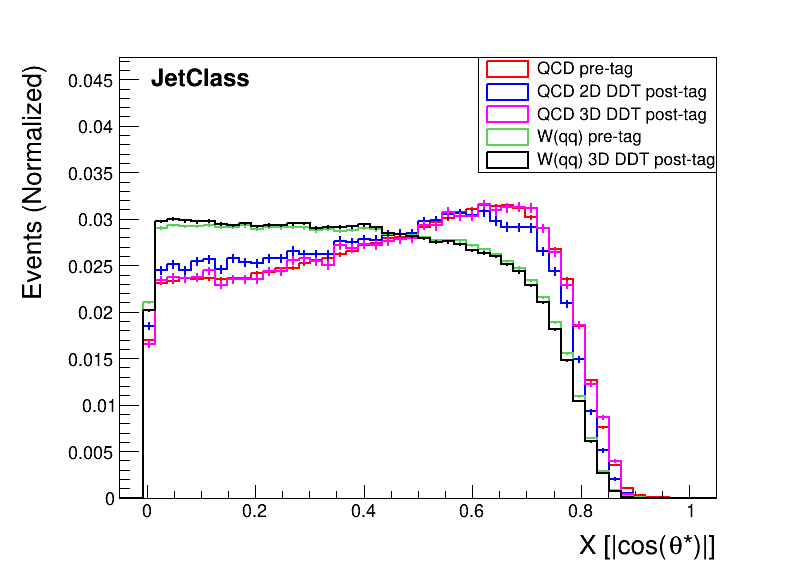}
    \caption{Left: Normalised soft-drop mass distributions for QCD background jets before and after tagger selections using different DDT configurations. Right: Corresponding distributions of $X$ (here $X=|\costh|$) for QCD background jets and $W$ signal jets. The 2D DDT selection, which decorrelates the tagger score from mass, changes the shape of the $X$ distribution. The 3D DDT selection also decorrelates the score from $X$ and has a negligible effect on this shape, particularly for the background. The study uses the JetClass dataset~\cite{qu_2022_6619768} and the ParT tagger~\cite{Qu:2022mxj}.}
    \label{fig:DDT}
\end{figure}

Evaluated on the public JetClass dataset \cite{qu_2022_6619768} using the scores of the ParT \cite{Qu:2022mxj} and ParticleNet \cite{Qu:2019gqs} tagger networks, the three-dimensional DDT successfully flattens the QCD selection efficiency as a function of $X$ with minimal loss in signal efficiency.
As shown in Figure~\ref{fig:DDT} (right), applying a standard 2D DDT selection (designed to decorrelate the tagger score from mass) still sculpts the QCD distribution in $X = |\cos\theta^*|$ relative to the pre-tag spectrum, shifting events toward smaller values of $|\cos\theta^*|$, whereas the 3D DDT leaves both the QCD background and $W(qq)$ signal shapes unperturbed across the full $X$ range. At the same time, Figure~\ref{fig:DDT} (left) confirms that adding the third dimension does not degrade mass decorrelation: the post-tag QCD $m_{\mathrm{SD}}$ distribution closely follows the pre-tag spectrum, with a post-tag/pre-tag ratio consistent with unity across the mass distribution.
This can also be carried out using different observable definitions of $X$, which can then be systematically ranked by decorrelation quality. 
The result is a tagger-agnostic analysis blueprint for hadronic $W/Z$ polarisation measurements at the LHC and HL-LHC.

It is especially of interest to compare the two different philosophies, \emph{i.e.} polarisation-aware taggers plus regression (Section~\ref{sec:ATLAStagger}) vs
polarisation-blind, decorrelated taggers plus template fits in unbiased
observables (presented in this section). The two approaches are clearly complementary: the
former maximises per-event information, while the latter maximises robustness of the background estimate, and both should be exercised on the proposed common open dataset.

{

\subsection{A polarisation-aware classification and regression tagger in ATLAS}\label{sec:ATLAStagger}

ATLAS recently released first public results on a polarisation-aware extension~\cite{ATLAS-JETM-2026-01} of its boosted-boson taggers~\cite{ATL-PHYS-PUB-2021-029,ATLAS:2023zcb} (Section~\ref{sec:flavtag}).
The model is a ParT network~\cite{Qu:2022mxj} with two output heads: a five-class classification head ($W_{\rm L}$, $W_{\rm T}$, $Z_{\rm L}$, $Z_{\rm T}$, $q/g$) and a regression head that predicts $\costh$ and the kinematics of the two truth-level subjets.
The tagger is trained on the constituents of anti-$k_t$ $R=1.0$ large-$R$ jets built from Unified Flow Objects (UFOs) and groomed with soft drop~\cite{ATLAS:2020gwe}.
This is a natural polarisation-aware extension of current boson taggers. Beyond the polarisation classes, the key addition is the regression head: where classification is intrinsically limited, it recovers physically meaningful, polarisation-sensitive quantities.
Jets are labelled as boson-initiated following Ref.~\cite{ATL-PHYS-PUB-2021-029}, and the training uses \textsc{Pythia}~8 samples with exclusively longitudinally or transversely polarised bosons.
The regression targets are $\costh$ and the $(p_{\rm T},\eta,\phi)$ of the two truth subjets re-clustered with the Cambridge/Aachen algorithm, and the regression head is optimised on boson-initiated jets only.

The $q/g$ rejection is found to depend on the polarisation state of the boson (Fig.~\ref{fig:atlas-pol-tagger}, left).
Performance is studied for large-$R$ jets with transverse momenta between 200 and 2500~GeV, both in bins of jet $p_{\rm T}$ and at a fixed 50\% signal efficiency as a function of $p_{\rm T}$.
The L-vs-T discrimination is confirmed to be intrinsically hard: a longitudinal boson decaying at large $\costh$ is kinematically indistinguishable from a transverse one with the same decay angle.
The ParT discriminant performs close to the upper bound obtained from the truth-parton-level $\costh$, showing that the limitation is physical rather than due to the tool.

On the regression side, the performance is encouraging.
The regressed $\costh$ has the same response for jets initiated by longitudinally and transversely polarised bosons.
Its absolute resolution, defined as half the width of the narrowest interval containing 68\% of the response distribution (regressed minus target), is 0.10--0.15.
This is significantly better than reclustered subjets;
at low $\costh$, the regressed variable shows a hard lower edge (a ``wall'') due to the limitation of the ATLAS detector resolution.
The regressed subjet kinematics also outperform reconstructed subjets. Together, these provide experimental observables directly sensitive to polarisation in hadronic decays (Fig.~\ref{fig:atlas-pol-tagger}, right).

The model has been integrated into the ATLAS software framework, Athena~\cite{ATLAS:2021amm}, through
the ONNX interface of the boosted-jet tagging tools. A first comparison of data and simulation in dijet- and $V$+jets-enriched selections, using 28~fb$^{-1}$ of Run-3 data collected in 2023 at $\sqrt{s}=13.6$~TeV, shows well-modelled discriminant and regressed-$\costh$ distributions.
Beyond calibration, a key open question is how to treat the model dependence introduced when polarisation information enters an event-level discriminant. This applies to any polarisation-aware tagger and is one of the main tasks for the community effort proposed in Section~\ref{sec:proposal}.

\begin{figure}
    \centering
    \includegraphics[width=0.49\linewidth]{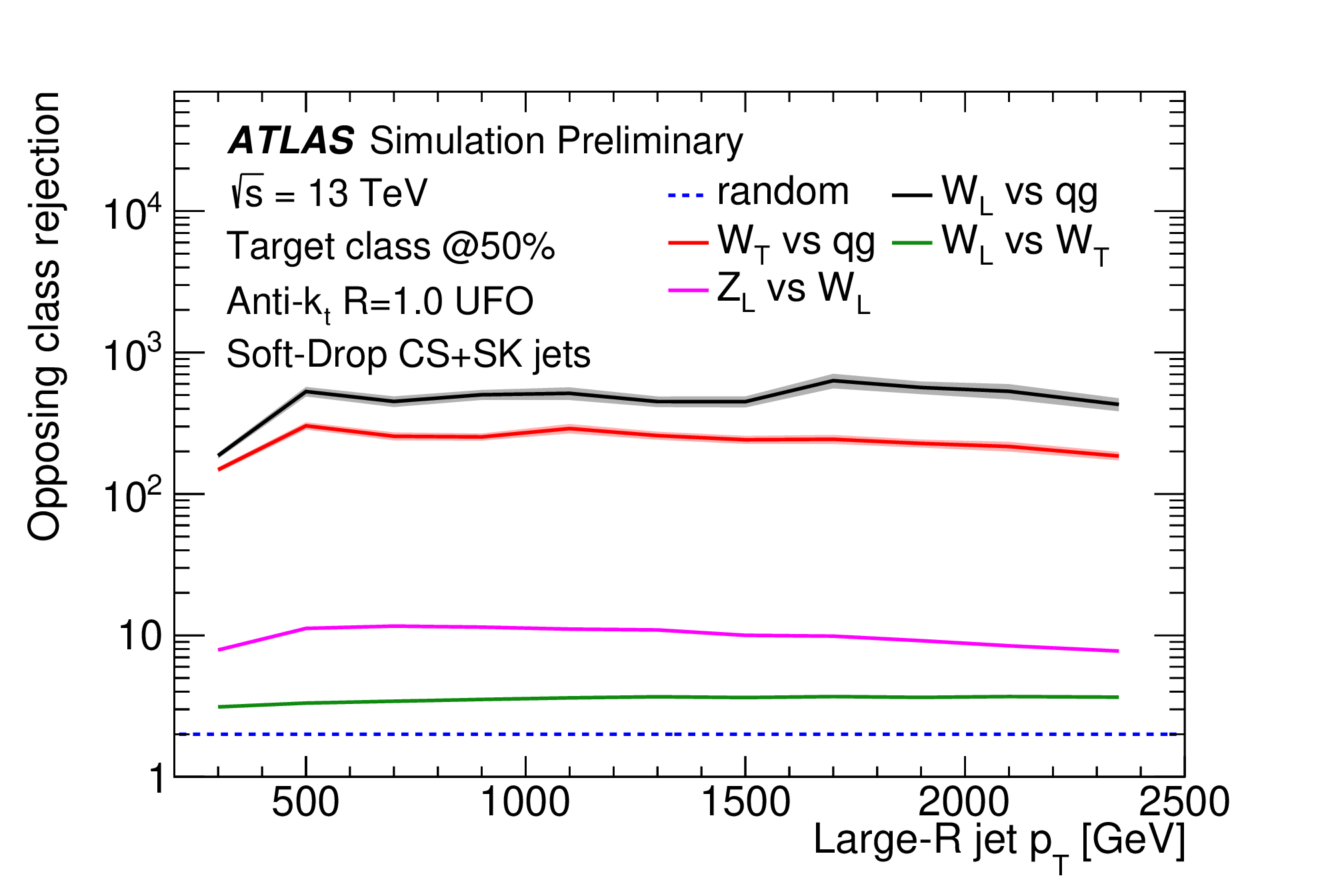}
    \includegraphics[width=0.49\linewidth]{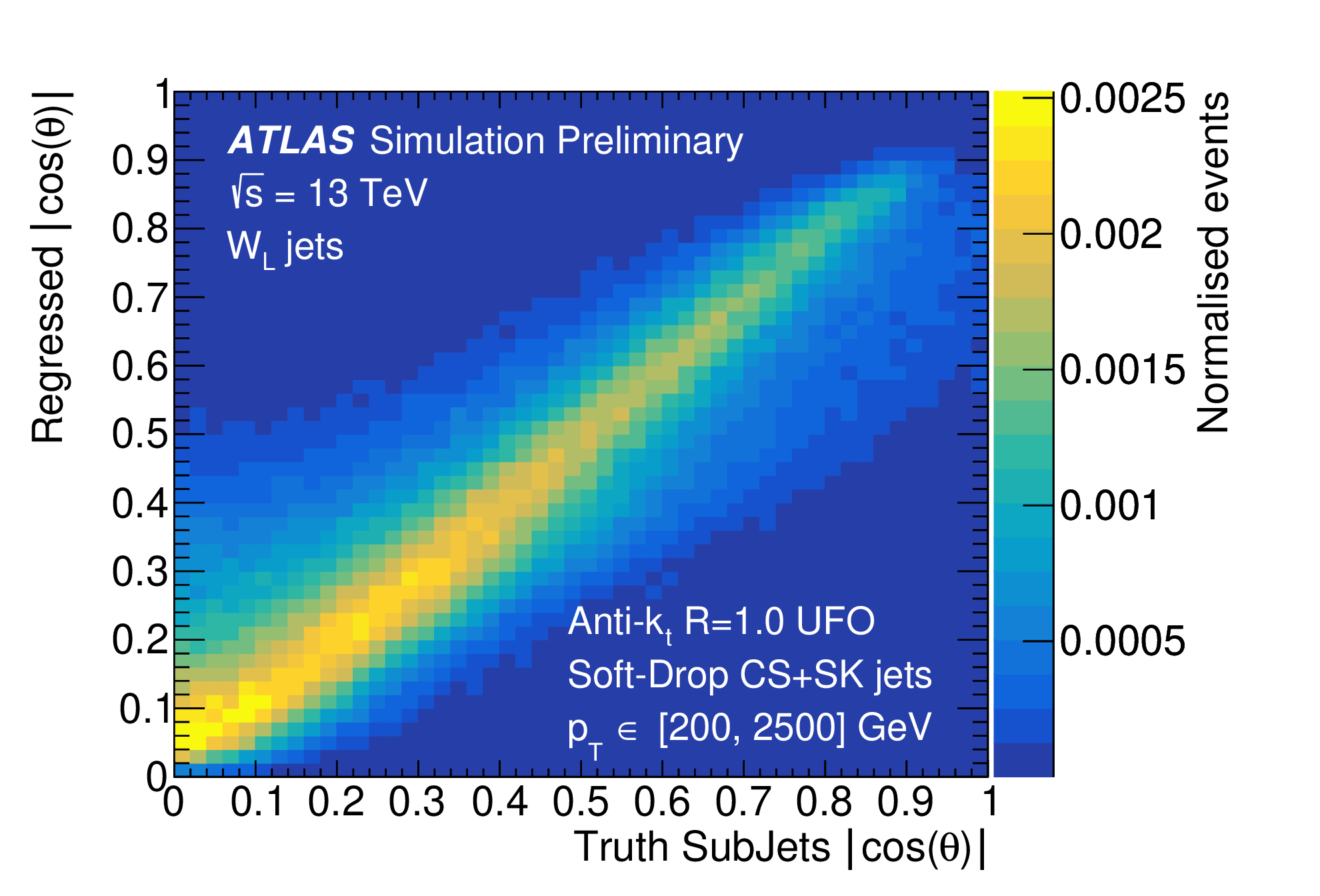}
    \caption{
    Left: Rejection of the opposing class as a function of the UFO large-$R$ jet transverse momentum for a fixed 50\% efficiency of the target class. The classification problem for various classification tasks, $W_L$ vs q/g, $W_T$ vs q/g, $W_L$ vs $W_T$ and $Z_L$ vs $W_L$ are shown.
    Right: Two dimensional distributions of the regressed $|cos(\theta)|$ variable against the target variable built using the reclustered truth subjets for longitudinal $W$ boson-initiated jets.
    }
    \label{fig:atlas-pol-tagger}
\end{figure}

\subsection{Amplitude-assisted tagging}\label{sec:amplitudeassisted}

Recently, an amplitude-assisted machine-learning framework has been proposed \cite{Grossi:2023fqq} to extract EW-boson 
polarisation information, progressively moving from a proof-of-concept (for $Z$ plus jet) towards realistic LHC applications \cite{Cruz-Martinez:2026uud} in diboson processes.
The idea is to use the helicity decomposition of matrix elements as the learning target, solving a task which can be both regression and binary classification.
Instead of assigning events to longitudinal or transverse categories, NNs are trained to predict the continuous longitudinal contribution of the squared matrix element at event level. This provides a theoretically well-defined polarisation estimator, directly connected to the spin structure of the hard process, while avoiding the limitations of traditional angular analyses (where polarisation is extracted statistically from decay distributions). This approach has been extended \cite{Cruz-Martinez:2026uud} to higher perturbative accuracy by including NLO QCD corrections and parton-shower effects in the case of $ZZ$ inclusive production in a fiducial ATLAS volume \cite{ATLAS:2023zrv}, relying on NLO weights from the {\sc Powheg-Box-Res/VV\_pol} event generator \cite{Haisch:2025jqr}. The amplitude-assisted regression remains rather stable beyond leading order and machine-learning models (fixed-width FFNN, autoencoder-like, and ParticleNet-based architecture) can reproduce the doubly longitudinal cross section even in the presence of realistic collider effects. These studies establish a framework where perturbative calculations provide the physically meaningful target, while ML provides an efficient event-by-event reconstruction tool.

A similar effort \cite{Bachmann:2026yhb} is being carried out in a process-independent manner using the {\sc SHERPA} framework, which can provide all polarisation fractions, including interference components, fully differentially~\cite {Hoppe:2023uux,Hoppe:2026fge}. The conditional expectations of these fractions are shown to provide the optimal polarisation separation given the experimentally accessible information. They can be approximated by neural networks and can thus be employed in polarisation measurements to reach the highest possible sensitivities. A differential measurement of the observable further provides a model-agnostic tool to study BSM effects that modify the polarisation. While the study has demonstrated the method on $ZZ$ inclusive production, it can be applied to other process of interest, including vector boson scattering and hadronic decay channels.

Since hadronic decays are experimentally challenging because the original quark directions are not directly accessible and the polarisation information is modified by QCD effects (radiation, clustering, and hadronisation), the amplitude-assisted strategy is especially attractive because it removes the need for an explicit reconstruction of decay angles: the NNs can instead learn the polarisation content directly from the complete hadronic final state.
It is plausible that by combining amplitude-level targets with modern jet architectures, \emph{e.g.} ParticleNet, could enable event-level $L$-vs-$T$ tagging of boosted $W/Z$ jets. 

\begin{figure}
    \centering
    \includegraphics[width=0.4\linewidth,page=9]{figures/network_comparison_nlops.pdf}
    \includegraphics[width=0.45\linewidth,page=1]{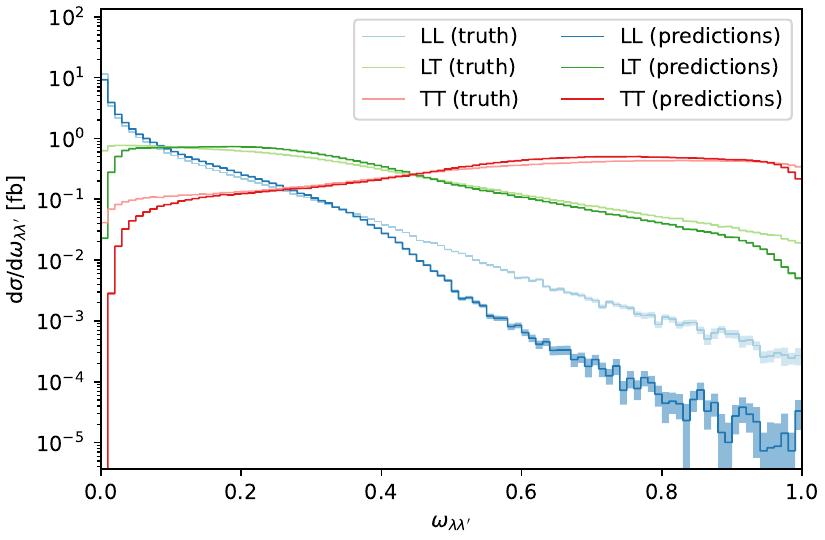}
    \caption{Differential cross sections as functions of the LL, LT+TL and TT fully differential polarisation fractions in inclusive $ZZ$ production ($r_{\rm \lambda\lambda'}$ and $\omega_{\rm \lambda\lambda'}$, in the respective notations). MC-truth polarisation fractions (dubbed `POWHEG' and `truth', respectively) are compared with various predictions from NN models for their conditional expectations given the four-momenta and particle types of the four charged leptons. Figures from Refs.~\cite{Cruz-Martinez:2026uud} (left) and~\cite{Bachmann:2026yhb} (right).}
    \label{fig:ML-AMP-ASSISTED}
\end{figure}

\section{Quantum approaches}\label{sec:quantum}
\label{sec:QC}

Quantum computing is emerging as a new paradigm in HEP, with potential applications ranging from simulations and precision calculations to data analysis. Certain problems do admit a natural formulation within this new computational framework, either because of their underlying quantum mechanical nature or due to the large dimensionality and complex correlation of their components. At the time of writing, applications to LHC measurements and precision theory predictions remain largely at an exploratory level. 
There are two main quantum computational paradigms:
\begin{itemize}
    \item Gate-based quantum computing: based on programmable quantum circuits, it has gained considerable attention mostly thanks to variational quantum algorithms (VQAs), 
    particularly in the context of noisy intermediate-scale quantum (NISQ) hardware.
    \item Quantum annealing: primarily designed to solve combinatorial optimisation problems, quantum annealers are naturally suited to optimisation problems formulated as quadratic unconstrained binary optimisation (QUBO) models or equivalent Ising Hamiltonians.
\end{itemize}

Quantum machine learning (QML) uses parameterised quantum circuits, tuned by a classical optimiser, as machine-learning models that can exploit quantum effects such as superposition and interference. These circuits can be run on real quantum hardware or simulated on a classical computer.

Quantum computing and QML have been investigated for a broad range of HEP applications, including particle tracking, event reconstruction, jet classification, anomaly detection, and statistical inference. This section is focused on where quantum and quantum-inspired approaches can be complementary to classical ML techniques, especially in cases where compactness, physics-informed representation, modelling robustness, and computational scalability can be as important as raw performance. 

In the studies reported below, the quantum circuits are mostly simulated on classical computers. Exact simulation of $n$ qubits needs memory that grows as $2^n$, so it is limited to a small number of qubits. Real quantum hardware has so far been used only for small-scale tests of simplified networks. Only the gate-based paradigm is used in what follows. Quantum-inspired approaches borrow quantum ideas, such as tensor networks or quantum-information quantities, but run entirely on classical hardware.

\subsection{Quantum Lund plane for VBS}

As introduced above, QML makes use of quantum-computing concepts, such as superposition and quantum interference, to enhance ML algorithms. The most practical QML methods rely on hybrid architectures, where variational quantum circuits (VQCs) are trained together with classical optimisers. Although quantum advantage has not yet been demonstrated, QML is a promising approach for applications with structured data in HEP. Within this context, jet substructure is a notable example, where quantum circuits are used to encode particle-level information and perform tasks such as boosted-object identification and EW-boson polarisation tagging. This is the case of the Lund-Plane-to-Bloch encoding ({\sc LP2B}), which is shown in Figure~\ref{fig:QML-L2B}, left.
The proposed encoding \cite{Napolitano:2026gge} maps each Lund declustering node,
through a differentiable and trainable stereographic projection, onto a qubit
of a Quantum Tree Tensor Network (QTTN), that features a topology mirroring the Cambridge--Aachen declustering tree (kept shallow via a $\ln k_t > 1$ cut), with CRY
gates, variational layers, and readout. An important aspect of the representation is its IRC safety. This IRC-safe representation has been benchmarked against standard BDTs and MLPs on Lund inputs, the LundNet-2 GNN, and a 1P1Q-style VQCs (see Section~\ref{sec:QINN}), 
on tasks that include $W$ tagging, top tagging,
and $W$/graviton polarisation discrimination.
The QTTN reaches competitive
performance with very few parameters and no sign of overfitting even
with a small sample (10$^3$) of training jets. 
The results above come from classically simulated circuits. As a check, a simplified QTTN was also run on real quantum hardware (SpinQ Triangulum, 3 qubits), giving an AUC compatible with simulation ($0.58\pm0.02$ vs $0.60\pm0.02$). This tests the effect of hardware noise at small scale; it does not yet probe the full model.
As also suggested by results of classical ML approaches (see Section~\ref{sec:ATLAStagger})
polarisation tagging is \emph{difficulty-limited} ($W_T$ and $W_L$ are the same particle, so
methods saturate quickly). For this task, whilst low-level, constituent-based approaches
inherit QCD-modelling (PS, hadronisation) uncertainties of up to
$\sim$40\%, IRC-safe high-level inputs, such as the Lund-plane, are more
resilient. This is especially important for analyses with large QCD backgrounds in
the signal region. 

\begin{figure}
    \centering
    \includegraphics[width=0.49\linewidth]{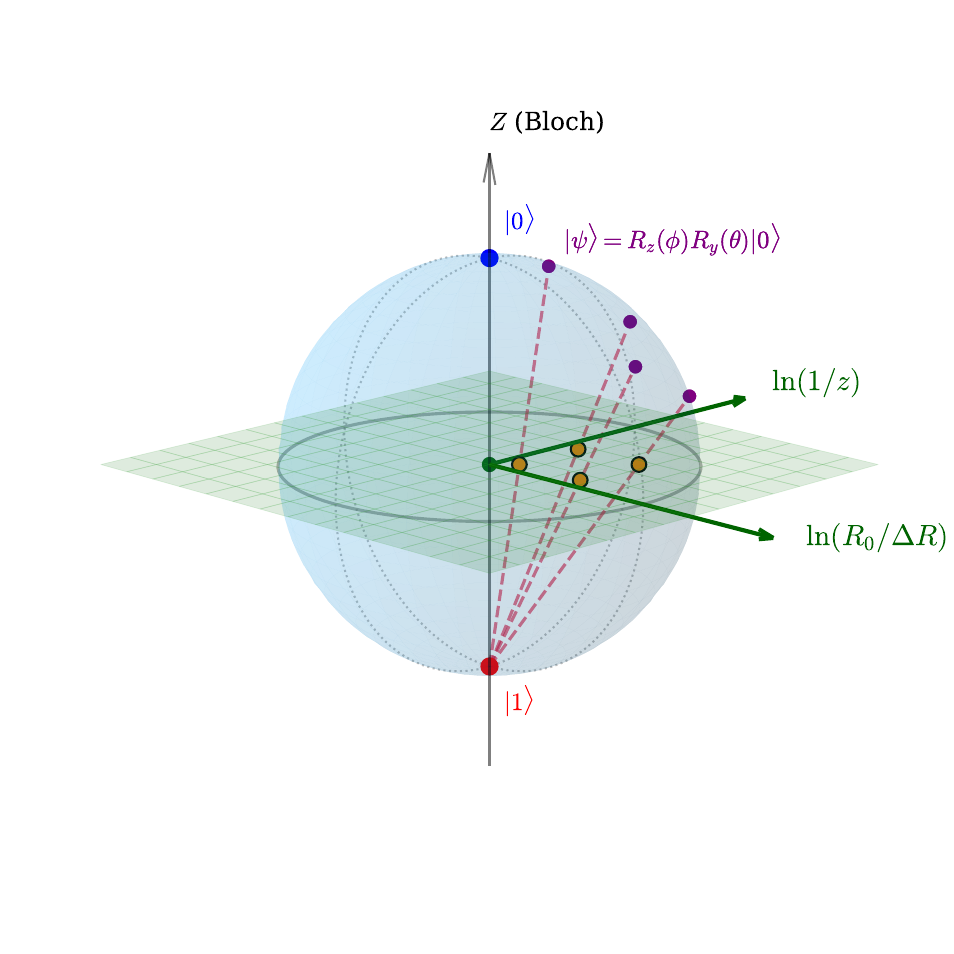}
    \includegraphics[width=0.45\linewidth]{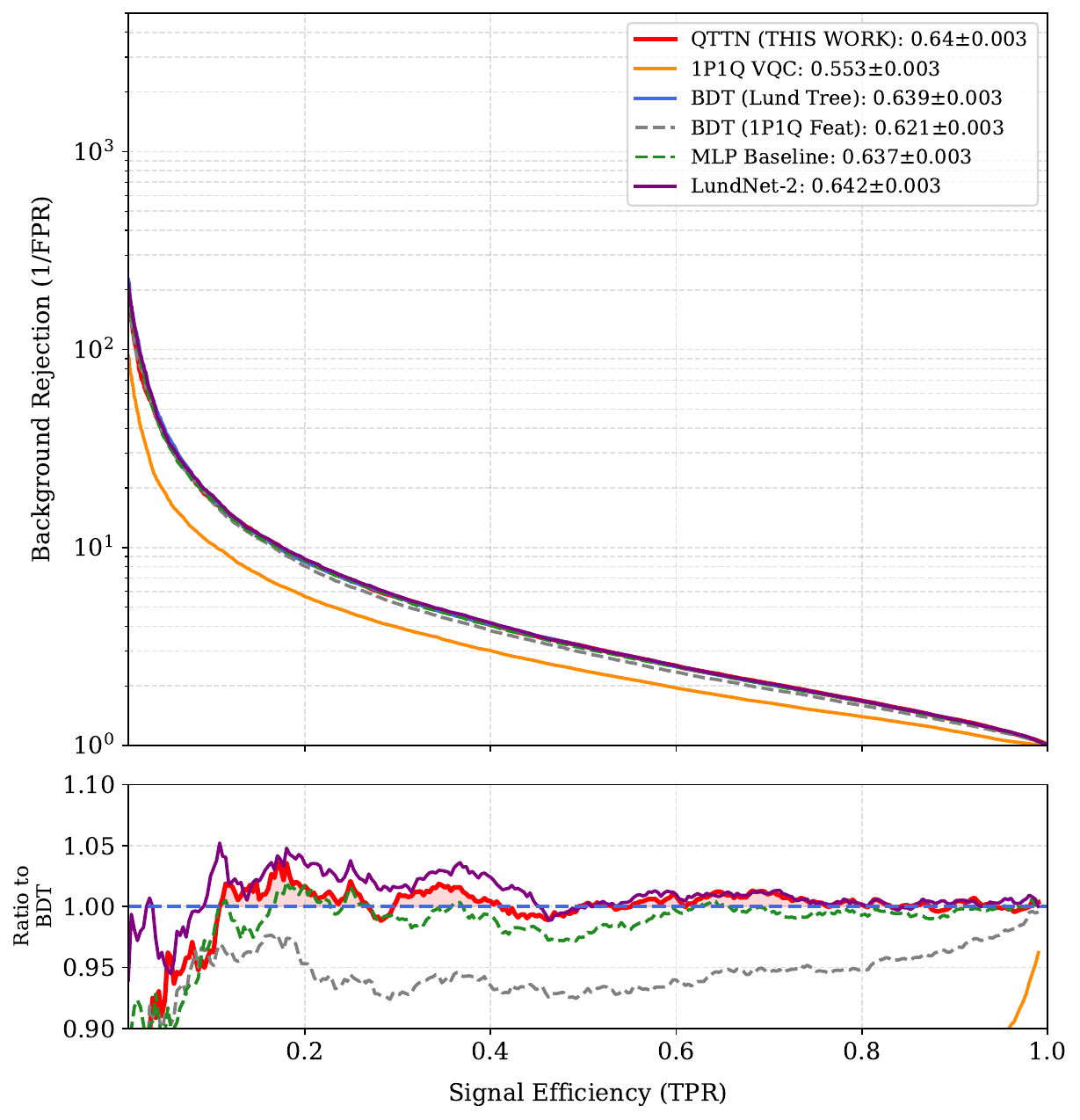}
    \caption{Left: the Lund Plane to Bloch (LP2B) encoding, a stereographic projection of the Lund Plane onto the Bloch sphere allowing a compact representation of the radiation history of the jet. Right: the performance of the QTTN VQC (red) on polarisation tagging, compared to classical baselines. Figures from Ref.~\cite{Napolitano:2026gge}. }
    \label{fig:QML-L2B}
\end{figure}

\subsection{Quantum-Informed Neural Networks}\label{sec:QINN}
Quantum-Informed Neural Networks (QINNs), first introduced in \cite{Bal2025:qinn}, define a broad class of machine-learning methods that use quantum-information-theoretic quantities, such as Hilbert-space embeddings and quantum feature maps, to augment and improve the performance or training convergence of classical machine-learning models. These quantities are calculable on current simulator frameworks, and therefore do not require access to fault-tolerant hardware.
In this context, a quantum-geometric
representation of jets built using a variational quantum circuit is injected downstream as an additional complementary representation into larger classical networks. 
Jets are encoded onto a quantum system using the one-particle-one-qubit (1P1Q)~\cite{Bal:20251p1q} scheme (with up to
the ten highest-$\pT$ constituents, with features $(\pT,\eta,\phi)$ relative to the jet). This 1P1Q mapping, with three learnable parameters per qubit, allows each $3\times 3$ block of the Quantum Fisher Information
Matrix (QFIM) of the manifold to be interpreted as a learned summary of two-particle correlations. It is observed that for hadronically decaying top jets (shown in Figure~\ref{fig:QML-QINN}, left), large off-diagonal QFIM blocks connect constituents belonging to different subjets, while for light quark- or gluon-initiated jets, these elements are suppressed in comparison. 
Three applications were demonstrated: (i) a training-free,
QFIM-only prototype classifier reaching VQC-level performance with faster,
more stable convergence when used as initialisation, (ii) a non-trainable graph
classifier and a trainable GNN ({\sc QuantumConv1D}) whose messages are augmented
with QFIM sub-matrices, converging faster and outperforming the classical
benchmark, and (iii) {\sc Quiver}~\cite{Bal2026:quiver}, which injects QFIM tokens and attention biases into
the state-of-the-art ParT, giving statistically significant
improvements (shown in Figure~\ref{fig:QML-QINN}, right) over five runs on top tagging and $H\to c\bar c$. 
While currently limited by the qubit simulability ceiling, the 1P1Q and QUIVER frameworks can be extended to the tagging of boosted $W/Z/H$-initiated jets. Initial studies in this direction so far have shown promise, with direct relevance for polarisation tagging. Furthermore, another improvement is expected to come from the design of hybrid quantum-to-classical pipelines beyond qubits, extending to higher-level quantum systems such as qutrits or qumodes.

\begin{figure}
    \centering
    \includegraphics[width=0.45\linewidth]{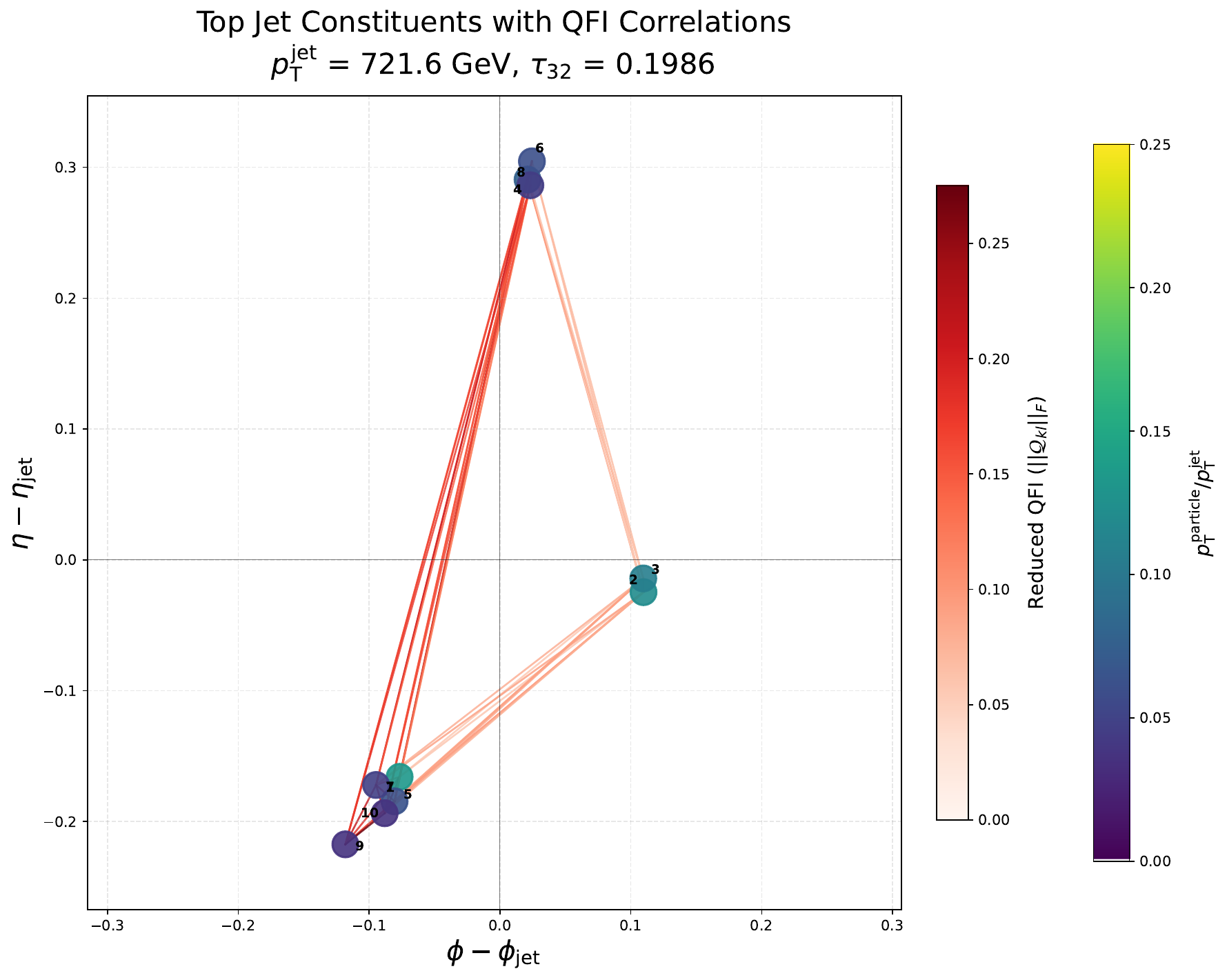}
    \includegraphics[width=0.432\linewidth]{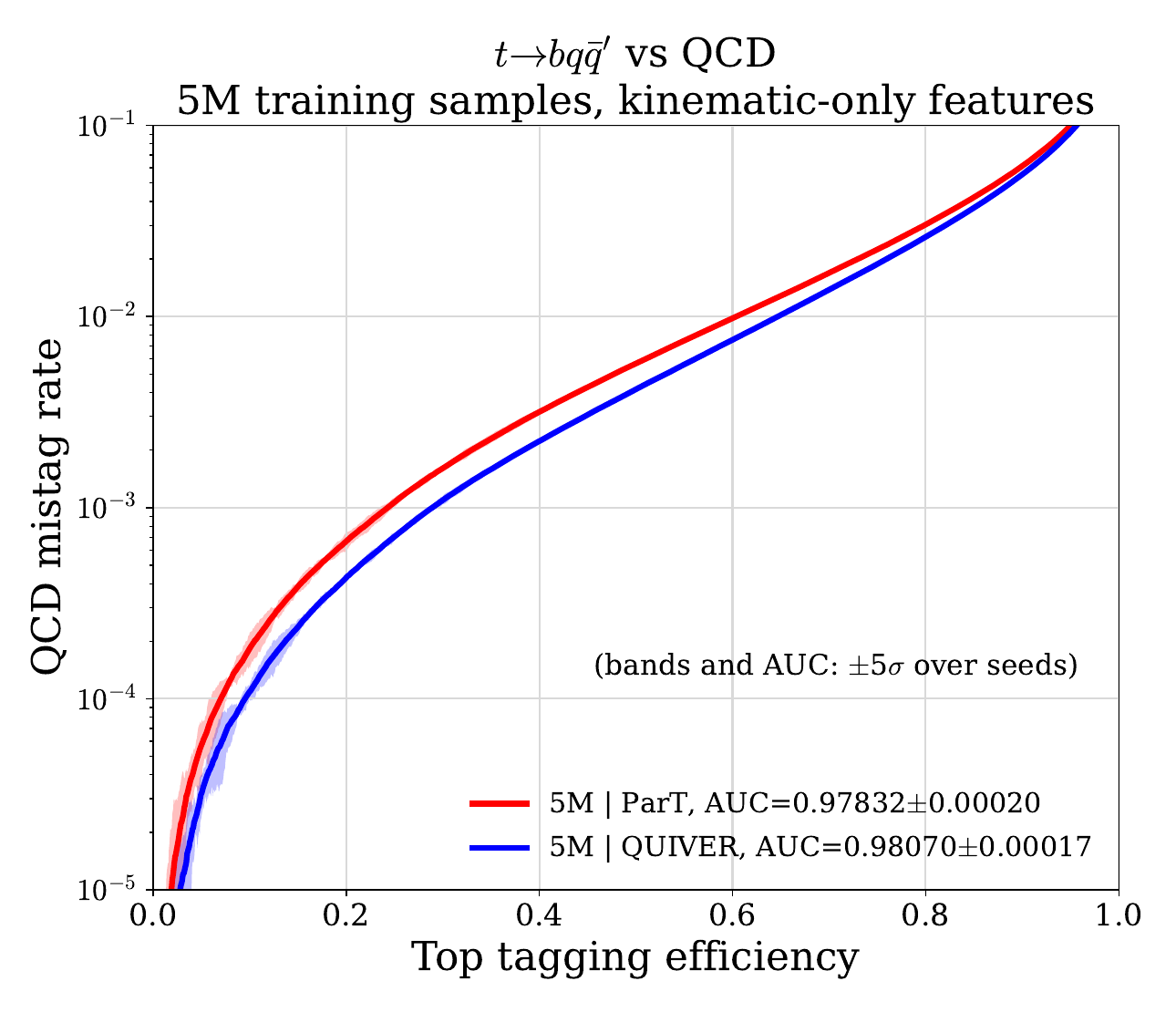}
    \caption{Left: Large off-diagonal QFIM entries connect the constituents (under the 1P1Q mapping) that belong to different subjets within a jet arising from a fully hadronic top quark effect. These elements are observed to be suppressed for light quark- or gluon-initiated jets. Right: The {\sc Quiver} framework uses QFIM token injection into the state-of-the-art ParT algorithm. This leads to a clear improvement in the AUC score, which remains statistically significant even at the level of $5\sigma$. Figure from Ref.~\cite{Bal2026:quiver}.}
    \label{fig:QML-QINN}
\end{figure}

\section{Prospects for boosted semi-leptonic channels in diboson processes}\label{sec:prospects}
%

Building on the state of the art and the tools reviewed in Sections~\ref{sec:semilepintro}, \ref{sec:classML} and \ref{sec:QC}, this
section assesses what they could deliver in realistic analyses, using phenomenological projections for
polarisation measurements in boosted semi-leptonic diboson final states.

The semi-leptonic diboson channel offers an opportunity to extend diboson polarisation measurements to the boosted regime, benefiting from the larger hadronic branching fractions while retaining the possibility of reconstructing the other boson through its leptonic decay. To investigate the potential of this channel with the HL-LHC statistics, we consider two complementary production processes: inclusive diboson production ($ZV$) and electroweak diboson production in association with two jets ($ZVjj$), the latter providing access to VBS. In both cases, the $Z$ boson is required to decay into electrons or muons, while the hadronically decaying vector boson is studied in the boosted topology, requiring $p_T^V>200$~GeV, where its decay products are reconstructed within a single large-radius jet.
Polarised signal samples are generated at LO accuracy using {\sc MadGraph}+{\sc Pythia}, together with realistic kinematic selections designed to approximate an experimental analysis~\cite{ATLAS:2025omi}. The dominant $Z+$jets background is also considered. The performance of the boosted hadronic-boson tagger is emulated by assuming a signal efficiency of 50\% and a background rejection of 50, corresponding to a representative working point demonstrated in ATLAS boson-tagging studies~\cite{ATLAS:2016wtag}.

\subsection{Inclusive $ZV$ Production}
A first study concerns inclusive $ZW$ production. There, the RAZ effect leads to characteristic features in the polarisation composition of the diboson system. This effect has already been exploited by ATLAS in the fully leptonic channel to define a longitudinally enriched phase space~\cite{ATLAS:2024qbd}. The selections applied to the $ZW$ system are those from Ref.~\cite{ATLAS:2024qbd} for the semi-leptonic $ZV$ final state. In the selected phase space, the doubly longitudinal polarisation fraction $f_{LL}$ reaches approximately 20\%. The sensitivity to this component is then evaluated using high-level kinematic observables, including the rapidity separation between the two vector bosons ($\Delta Y$) and the angular variable $\chi = (1-\cos\theta_V)/(1+\cos\theta_V)$. These observables provide discrimination between the doubly longitudinal signal, other polarisation states, and the $Z$+jets background. The resulting significance exceeds $5\sigma$ for an integrated luminosity of $300~\mathrm{fb}^{-1}$, suggesting that this measurement could already be within reach of the current LHC dataset. This projection should, however, be interpreted with the caveat that systematic and theoretical uncertainties were not included in the study.
Additional projections were performed using the same analysis setup for the HL-LHC dataset, considering inclusive event yields in bins of the transverse momentum of the hadronically decaying boson, reconstructed as the leading large-$R$ jet. As shown in Figure~\ref{fig:prospects-semileptonic}, the projections indicate that an observation of the doubly longitudinal component could be achieved in the $200$--$300$~GeV bin, with evidence expected in the $300$--$400$~GeV bin. These results are obtained using inclusive yields in each $p_T^V$ bin, without exploiting further discriminating information. A dedicated statistical analysis incorporating polarisation-sensitive kinematic observables could therefore significantly improve the sensitivity and extend the accessible energy range.
Overall, this study highlights the potential of semi-leptonic diboson production for polarisation measurements with both the current LHC and future HL-LHC datasets. The sizeable event yields in this phase space also make it a promising environment in which to validate and benchmark approaches to hadronic polarisation tagging.

\subsection{Electroweak $ZVjj$ production}
The second study focuses on polarisation measurements in the VBS phase space with a boosted hadronically decaying boson, and explores different polarisation-aware analysis strategies to assess the sensitivity to the production of at least one longitudinally polarised boson. In particular, it compares a baseline analysis using conventional jet and lepton observables with an approach incorporating polarisation-sensitive information from the hadronic boson decay. The latter includes angular observables such as the decay angle $\cos\theta_q$, assumed to be reconstructed using jet-level regression, and exploited in a multivariate analysis based on a Boosted Decision Tree (BDT). The results show that including $\cos\theta_q$ improves the expected sensitivity, allowing evidence for the production of at least one longitudinally polarised boson, either leptonic or hadronic, to be reached with an integrated luminosity of approximately $700~\mathrm{fb}^{-1}$, compared with around $900~\mathrm{fb}^{-1}$ when relying on conventional observables alone.
Nevertheless, the sensitivity to the longitudinally polarised hadronic boson component remains limited, even with the expected HL-LHC dataset, as shown in Figure~\ref{fig:prospects-semileptonic}. These projections consider Standard Model interactions only. It is important to recall, however, that high-energy VBS is among the most sensitive channels for probing new physics effects in the electroweak sector, particularly those modifying the Higgs--gauge boson interactions. Such effects could alter the energy dependence and polarisation composition of the scattering amplitudes. Therefore, despite the challenging prospects for a Standard Model measurement, polarisation remains a valuable handle for exploring deviations from the Standard Model in the high-energy VBS regime.
\begin{figure}
    \centering
    \includegraphics[width=0.51\linewidth]{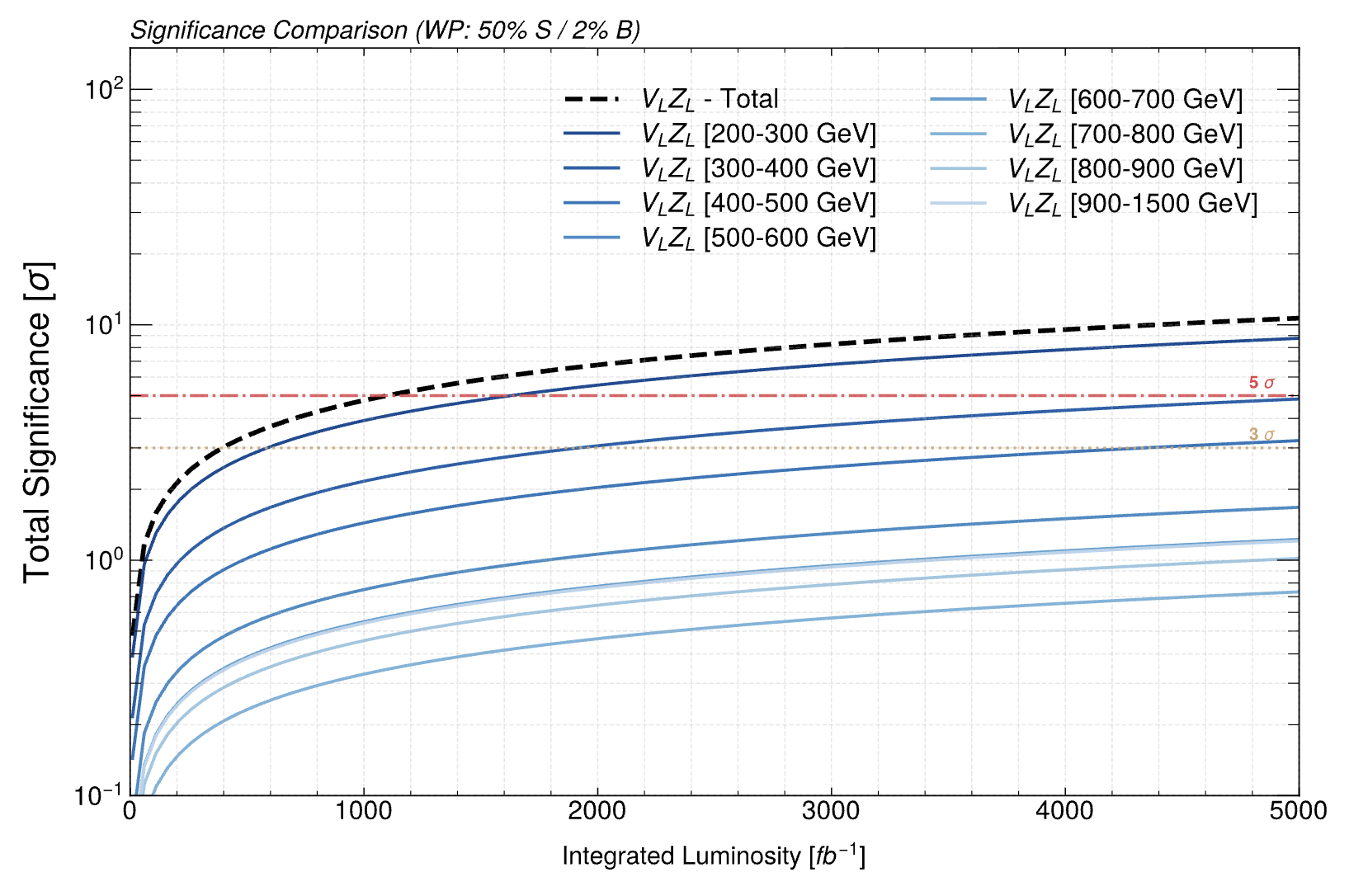}
    \includegraphics[width=0.46\linewidth]{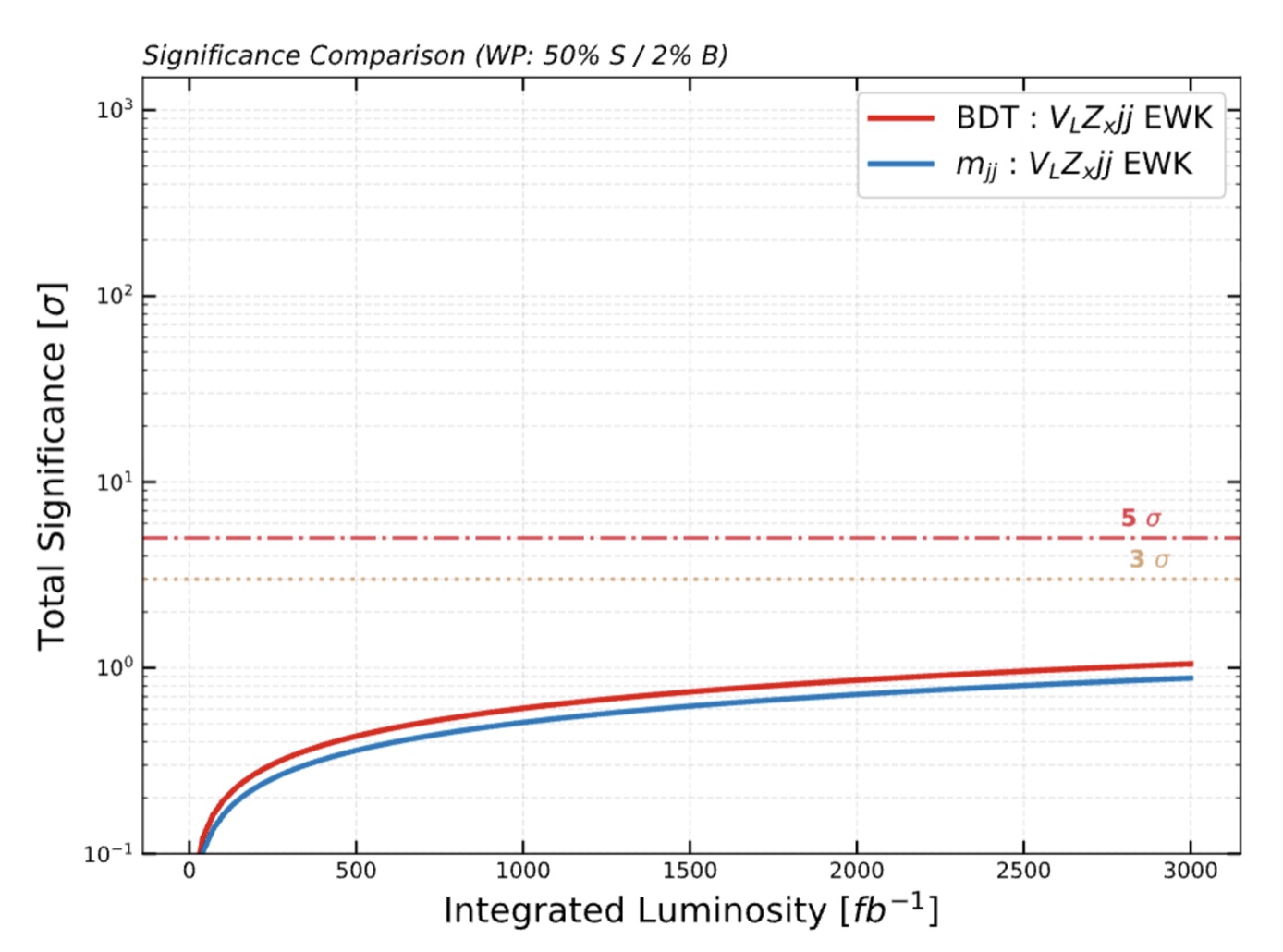}
    \caption{Expected significance as a function of integrated luminosity for (left) the doubly longitudinal component in inclusive diboson production, using the transverse momentum of the hadronically decaying boson, and (right) the longitudinally polarised hadronic boson component in electroweak $ZVjj$ production, using the dijet invariant mass ($m_{jj}$) and the BDT score. }
    \label{fig:prospects-semileptonic}
\end{figure}

\section{Discussion and outlook}
\label{sec:proposal}
In this final section, we aim at drawing a community roadmap towards a fair and comprehensive 
exploitation of classical and quantum ML tools in polarisation tagging of hadronically decaying EW bosons. 

A crucial ingredient for this purpose is the availability of theoretical predictions and, in particular, MC event generators
that cover hadronic decays of EW bosons at the highest possible accuracy.

As presented in Section~\ref{sec:theorypol}, the simulation of polarised-boson signals is quite advanced as far as leptonic decays of bosons are concerned, while significantly slower progress has been made for hadronic decays, owing to a number of modelling complications. These include the consistent combination of loop amplitudes in production and decay, the need for generalised schemes for the subtraction of infrared divergences of both QCD and QED origin in the hard scattering, more involved matching to PS algorithms when additional QCD radiation can also be emitted from the decays of EW bosons, and more demanding bookkeeping throughout the whole simulation tool chains.
Despite the importance of exploratory studies using low-accuracy event samples, such as the one presented in Section~\ref{sec:prospects}, it is now desirable that all MC tools are upgraded to comply with hadronic decays of polarised bosons
with higher QCD (and EW) accuracy.
The available MC tools for polarised-boson simulation are {\sc MadGraph\_aMC@NLO} \cite{BuarqueFranzosi:2019boy} (LO, PS matched and multi-jet merged), \sloppy {\sc SHERPA} \cite{Hoppe:2023uux,Hoppe:2026fge} (approximate NLO QCD, PS matched and multi-jet merged), {\sc POWHEG-BOX-RES} \cite{Pelliccioli:2023zpd,Haisch:2025jqr} (exact NLO QCD, PS matched), and fixed-order computations in the pole approximation from {\sc MoCaNLO} \cite{Denner:2026phn} (NLO QCD + NLO EW) and {\sc STRIPPER} \cite{Poncelet:2021jmj} (NNLO~QCD). However, in the modelling of hadronic decays, such tools are limited to LO accuracy.
The most natural advancement is to incorporate (exact or approximate) NLO QCD corrections in the decay of polarised bosons in {\sc SHERPA} and {\sc POWHEG-BOX-RES}, validating with fixed-order NLO QCD results from {\sc MoCaNLO} \cite{Denner:2022riz}, and reweighting event samples with fixed-order NLO EW ({\sc MoCaNLO}) and NNLO QCD ({\sc STRIPPER}) predictions. This approach is expected to reduce the QCD-modelling systematics, addressing the biases from LO-accurate templates (which are especially large in inclusive diboson production).
Higher-order effects in the hadronic decay could be compared to NNLO QCD fixed-order corrections in the NWA, similar to NNLO top-quark decay corrections in  Ref.~\cite{Behring:2019iiv}.
Such improvements, on top of an agreement on the definition of polarised signals (frame choices, treatment of off-shell and interference effects), would allow us to estimate the size of higher-order corrections and the interplay with PS matching in boosted topologies of hadronically decaying bosons, as well as to quantify PS- and hadronisation-modelling uncertainties on polarisation-sensitive jet-substructure observables (where low-level taggers are vulnerable).

In light of benchmarking ML-based polarisation taggers, it is essential to assess the robustness of the
various approaches against theory-modelling systematics. To do so, samples generated with different perturbative accuracies, matching/merging strategies and PS configurations should be generated and passed to ML pipelines both at training and at testing level, as done for example in Ref.~\cite{Cruz-Martinez:2026uud} in the case of the amplitude-assisted approach (see Sect.~\ref{sec:amplitudeassisted}) for fully leptonic final states.

The taggers reviewed in this report reach comparable separation between longitudinal and transverse bosons through very different routes, and this diversity is both a strength and a difficulty for the field. Most recent gains come from large, general-purpose networks that take many raw, low-level inputs,
typically the full set of jet constituents, and that have no built-in knowledge of the boson polarisation. Such polarisation-agnostic architectures are expressive enough to exploit any feature that correlates with the training labels, including features whose modelling depends on the generator, the parton shower, or the detector simulation, rather than on the decay structure of the boson. A high AUC on a single simulated sample is therefore not, by itself, evidence that a tagger will deliver an accurate polarisation measurement on data. 
The problem is compounded by the absence of a common reference: published results rely on different samples, polarisation definitions, reference frames, and figures of merit, so that improvements claimed in one study cannot be directly compared with those of another. We argue that progress now depends less on new architectures than on a shared benchmark, in which tools and complete pipelines are evaluated on identical samples and judged by identical criteria. Establishing such a benchmark is one of the goals the COMETA community is currently pursuing.

A benchmark of this kind is only informative if it spans the full range of approaches, from simple and interpretable to complex and opaque. The IRC-safe high-level observables, combined in shallow classifiers, provide the natural baseline against which the added value of constituent-based deep networks and multi-task taggers (Sections~\ref{sec:classML} and~\ref{sec:ATLAStagger}) can be measured. Lund-plane and quantum-inspired methods (Sections~\ref{sec:quantum}--\ref{sec:QINN}) test whether physically motivated inputs preserve their robustness as training samples grow, while amplitude-assisted taggers (Section~\ref{sec:amplitudeassisted}) set an upper bound on the polarisation information available in each event, and thus indicate how far learned methods remain from the optimum.

The choice of metrics deserves equal care, since the quantities most often reported for jet taggers are not those that ultimately limit a polarisation analysis. Background rejection against light-quark and gluon jets remains a necessary first step, but it should be quoted separately for each polarisation state, because longitudinal and transverse bosons produce jets of different substructure and hence face different backgrounds. The more relevant question, however, is how precisely the longitudinal fraction $\fL$ can be extracted. We therefore advocate that taggers be compared through the expected uncertainty on $\fL$ obtained from a template fit of the tagger score $s$ to pseudo-data. Evaluated at luminosities representative of Run~3 and of the HL-LHC, this figure of merit translates classifier performance directly into physics reach, and it naturally penalises taggers whose gains in discrimination come at the cost of sculpting the background.

A complementary route is to regress the decay angle $\costh$ directly, rather than classify jets into polarisation states. A regressed angle has the advantage of being usable in the same template fits that are standard for leptonic decays, but only if its response is unbiased and identical for longitudinal and transverse bosons; otherwise the fit inherits a polarisation-dependent distortion that is difficult to correct. Resolution alone is therefore insufficient, and the benchmark should test the uniformity
of the response explicitly. The retained leptonic $Z$ boson in the semi-leptonic channel also allows a question that isolated-jet datasets cannot address: whether the polarisation information resides mainly in the decay angle, or in the production angle $\Theta$, at the level of the full event.
Comparing the growth of the $\fL$ uncertainty when either input is removed would show whether future effort is best spent on jet-substructure regression, on event-level reconstruction, or on their combination.

Finally, robustness must be treated as a primary result rather than a systematic afterthought. Training on one generator and shower combination and testing on another, for instance \textsc{Pythia} and \textsc{Herwig}, directly probes the concern raised above, namely that agnostic networks learn simulation-specific features. The resulting loss of precision and bias on  $\fL$ provide a simple measure of how much of a tagger's performance would survive contact with data. Taken together, these elements would turn the current collection of individual results into a reproducible comparison, and
would allow the community to identify which approaches are ready to be deployed in ATLAS and CMS analyses.

\section*{Note added}
While this report was in preparation, a related study by one of the authors of this document appeared~\cite{Bhattacharya:2026otu}, partially addressing some of the questions that this collective effort aims to tackle. 

\section*{Acknowledgements}
We are grateful to the University and INFN of Perugia for hosting the 
\href{https://indico.cern.ch/event/1601346/}{COMETA workshop on polarization tagging for hadronic boosted bosons},
which played a crucial role in the kick-off of this project. 
The authors acknowledge support from the European Union (EU) COST Action COMETA CA22130. 
The work of SD is co-funded by the EU Horizon Europe research and innovation programme under the Marie Sk{\l}odowska-Curie COFUND Postdoctoral Programme, grant agreement 101081355-SMASH and by the Republic of Slovenia and the EU from the European Regional Development Fund.
MG acknowledges support from FCT, Portugal. 
GP acknowledges financial support from the EU Horizon Europe research and innovation programme
under the Marie Sk\l{}odowska-Curie Action (MSCA) POEBLITA, grant agreement 101149251.
RP acknowledges that this research was funded by NCN 2024/55/D/ST2/00934.
AR is supported by the Emmy Noether Programme Deutsche Forschungsgemeinschaft (DFG), project 469666862.
GS is supported by the EU Horizon Europe research and innovation programme under the MSCA HIPFLAPP, grant agreement 101149076. 

\bibliographystyle{JHEP}
\bibliography{biblio}

\end{document}